\documentclass[11pt,onecolumn,journal]{IEEEtran}
\usepackage[T1]{fontenc}
\usepackage{amsmath,amssymb,amsthm,mathtools,bm}
\usepackage{graphicx,booktabs,array,tabularx,microtype,cite}
\usepackage[hidelinks]{hyperref}
\usepackage{placeins,needspace}
\allowdisplaybreaks[2]
\newtheorem{define}{Definition}
\newtheorem{theorem}{Theorem}
\newtheorem{lemma}{Lemma}
\newtheorem{proposition}{Proposition}
\theoremstyle{remark}
\newcommand{\E}{\mathbb E}
\newcommand{\R}{\mathcal R}
\newcommand{\J}{\mathcal J}
\newcommand{\at}{\operatorname{atanh}}
\newcommand{\KL}{D_{\rm KL}}
\newcommand{\ub}{\overline R}
\newcommand{\lb}{\underline R}

\newcommand{\sgn}{\operatorname{sgn}}

\newcolumntype{Y}{>{\raggedright\arraybackslash}X}
\title{Sum-Rate of Two-Terminal Source Coding with\\Doubly Symmetric Binary Sources and\\Equal Hamming Distortion}
\author{Jun Chen, Haoyu Sun, Yinfei Xu\thanks{The authors are ordered alphabetically.}
  \thanks{Jun Chen is with the Department of Electrical and Computer Engineering, McMaster University, Hamilton, ON L8S 4K1, Canada (e-mail: chenjun@mcmaster.ca).
		}
  \thanks{Haoyu Sun and Yinfei Xu are with the School of Information Science and Engineering, Southeast University, Nanjing 210096, China (e-mail: hysun@seu.edu.cn; yinfeixu@seu.edu.cn).
		}
        }
\begin{document}
	\maketitle
	\begin{abstract}
		
		We study the minimum sum-rate for two-terminal source coding of a memoryless doubly symmetric binary source under equal
		Hamming distortion constraints. We derive an upper bound by time-sharing between
		two Berger--Tung coding constructions. In
		the binary symmetric channel (BSC) construction, both encoders use binary symmetric test channels with independent noises. In the one-encoder construction, only one encoder
		describes its source and the decoder uses that description for both reconstructions. For the lower bound,
		we specialize the Wagner--Anantharam sum-rate inequality to a one-parameter family of remote sources.
		For fixed remote-source and reference-measure
		parameters and a fixed supporting slope, we reduce
		the optimization over all local test channels and
		reconstruction functions to two scalar maximizations.
		We establish necessary and sufficient conditions
		for the two bounds to coincide, with one condition
		corresponding to each achievable construction.
		The BSC condition determines the
		operational sum rate for all sufficiently small distortions at each fixed crossover probability
		$0<p<1/2$, and for every distortion if $p\ge 1/3$. The one-encoder condition determines the
		operational sum rate for $p<(9-\sqrt{33})/12$ and distortions sufficiently close to $1/2$. When both
		conditions fail, we prove a strict gap between the stated bounds. The operational sum rate in that region
		remains open.
	\end{abstract}

    \section{Introduction}\label{sec:intro}

The characterization of the rate region for two-terminal lossy
source coding is a longstanding open problem in information theory.
In this problem, two encoders separately observe the components of
a correlated source pair and communicate with a common decoder,
which reconstructs both components subject to individual distortion
constraints. A central question is how effectively the correlation
between the source components can be exploited when the encoders
operate separately.

Several classical results provide a foundation for understanding
this problem. When both source components are available to a single
encoder, Shannon's rate--distortion theorem~\cite{Shannon} gives
a single-letter characterization of the minimum rate. In the
lossless setting, the Slepian--Wolf theorem~\cite{SW} establishes
the remarkable fact that separate encoding incurs no penalty in
the minimum sum rate. The Wyner--Ziv theorem~\cite{WZ} characterizes
the rate--distortion function when one source component is available
as side information at the decoder. More generally, Berger and
Yeung~\cite{BY} determined the rate region when one component must
be reproduced losslessly and the other is subject to a distortion
constraint. When both components are to be reproduced with
nonzero distortions, however, a general single-letter
characterization remains elusive.

The two-terminal problem is a special case of the more general
multiterminal source coding problem, in which an arbitrary number
of encoders separately observe the components of a correlated
source vector. A fundamental coding scheme for multiterminal
source coding and many of its variants is the Berger--Tung (BT)
scheme~\cite{Berger,Tung}, which combines separate quantization
with random binning. The resulting single-letter inner bound on
the rate region serves as a benchmark for evaluating the
performance of other coding schemes. A central question in multiterminal source coding is when the
BT scheme is optimal. Two distinct approaches to improving upon
it illustrate the importance of both the reconstruction task
and the source distribution. In the related problem of computing
the modulo-two sum of correlated binary sources, K\"orner and
Marton~\cite{KM} demonstrated the advantages of using linear
codes to exploit the algebraic structure of the desired function.
Wagner, Kelly, and Altu\u{g}~\cite{WKA}, by contrast, showed
that the encoders can exploit common components of the sources
to coordinate their descriptions and thereby achieve rate pairs
outside the BT inner bound.

Much of the progress toward establishing BT optimality has relied
on either the high-resolution assumption or special structural
properties of the source and distortion models. For continuous
sources, Zamir and Berger~\cite{ZB} established the asymptotic
tightness of the BT inner bound in the high-resolution regime
under suitable regularity conditions. For the quadratic Gaussian
two-terminal source coding problem, Wagner, Tavildar, and
Viswanath~\cite{WTV} established that Gaussian BT test channels
suffice to achieve the entire rate region. Their converse exploits
a connection between two-terminal source coding and the estimation
of a remote source from separately encoded observations in the
CEO problem~\cite{CEO,Oohama}.
For the quadratic Gaussian multiterminal source coding problem,
Wang, Chen, and Wu~\cite{WCW} derived sufficient conditions for
the BT upper bound on the minimum sum rate to be tight and
showed that these conditions are satisfied in the high-resolution
regime for arbitrary positive definite source covariance matrices.
Wang and Chen subsequently extended this line of investigation
to the vector Gaussian two-terminal~\cite{WC13} and
multiterminal~\cite{WC14} source coding problems, establishing
the tightness of the BT bound on weighted sum rates in the
high-resolution and weak-dependence regimes. An important
distinction between these results and the asymptotic
characterization in~\cite{ZB} is that the former establish
exact optimality at sufficiently small but positive distortions.
For finite-alphabet sources, Courtade and Weissman~\cite{CW}
characterized the entire two-terminal rate region under
logarithmic loss by exploiting the entropy structure of the
distortion measure. The special properties underlying these
Gaussian and logarithmic-loss results are generally absent
for discrete sources under conventional distortion measures
such as Hamming distortion.

A more general approach to the converse was developed by Wagner
and Anantharam (WA)~\cite{WA}, who introduced an outer bound on
the rate region of multiterminal source coding involving remote
sources that render the encoder observations conditionally
independent. Recently, Chen, Sun, and Xu~\cite{CSX} established
that the WA outer bound coincides with the BT inner bound at
sufficiently small distortions for a broad class of finite-alphabet
two-terminal source coding problems. In particular, their result
applies when the source distribution has full support, the
reconstruction alphabets coincide with the corresponding source
alphabets, and the distortion measures vanish precisely when the
source and reconstruction symbols agree.

Although the result in~\cite{CSX} characterizes the entire rate
region in the low-distortion regime, it leaves two important
questions unanswered. First, the distortion threshold below which
the two bounds coincide is specified only in the form of an
existence result. While the estimates in the proof can, in
principle, be made explicit, the resulting lower bound on the
threshold is likely to substantially underestimate the actual
threshold, owing to the generality of the analysis. Second, the
characterization still involves an optimization over the BT test
channels and does not explicitly identify the optimal coding
scheme. It is therefore worthwhile to examine specific
source--distortion models for which a more refined analysis can
reveal both the extent of the optimality regime and the structure
of the optimal test channels.

In this paper, we undertake such a study for the two-terminal
source coding problem with a memoryless doubly symmetric binary
source (DSBS) under equal Hamming distortion constraints. This
is arguably the simplest nontrivial instance of multiterminal
lossy source coding. The source distribution is specified by a
single crossover probability $p$, and the fidelity requirements
are specified by a single distortion parameter $D$. Despite
this simplicity and the considerable symmetry of the problem,
even the minimum sum rate has not been fully characterized.
Moreover, the model exhibits a fundamental tradeoff between
describing the two source components separately and exploiting
their correlation to reconstruct both components from a
description of only one of them. Understanding how this tradeoff
depends on the source correlation and the distortion level is
of interest in its own right.

The work most closely related to ours is that of Avasarala,
Sriram, and Jana~\cite{ASJ}, who studied the BT inner bound for
the DSBS sum-rate versus sum-distortion problem. They proposed
two closed-form rate expressions, established certain local
optimality properties, and provided numerical evidence in support
of their conjectured characterization of the BT bound. By the
symmetry of the DSBS, a sum-distortion constraint of $2D$ yields
the same minimum sum rate as two individual distortion constraints
of $D$. Indeed, time-sharing equally between a code and its
counterpart obtained by interchanging the two terminals equalizes
the distortions while preserving the sum rate. Related extremal
problems for the DSBS have also been investigated by Yu~\cite{Yu},
who characterized its Gray--Wyner and mutual information regions.
In contrast to the Gray--Wyner setting, where a single encoder
observes both source components, the separate observation
constraints in the present problem introduce additional
difficulties in establishing a matching converse.

The main contribution of this paper is an analytical
characterization of the operational minimum sum rate over a
substantial portion of the source--distortion parameter space.
In particular, we identify two distinct regimes of optimality
corresponding to two simple BT coding constructions. In the first
construction, both encoders employ binary symmetric channels
(BSCs) with independent noises, and each source component is
reconstructed from its respective test-channel output. In the
second construction, only one encoder is active at a time, and
the decoder uses its description to reconstruct both source
components. The two encoders alternate their roles to meet the
equal distortion constraints. Time-sharing between these
constructions yields the lower convex envelope of their rate
curves and provides our upper bound on the minimum sum rate.

We establish that the two-BSC construction is optimal at all
sufficiently small distortions for every fixed $0<p<1/2$.
Moreover, when $p\ge 1/3$, this construction is optimal over the
\emph{entire distortion range}. Thus, for sufficiently weakly
correlated source components, the low-distortion restriction can
be removed altogether as far as the minimum sum rate is concerned.
On the other hand, when $p<(9-\sqrt{33})/12$, the one-encoder
construction is optimal at distortions sufficiently close to
$1/2$. Consequently, for sufficiently strongly correlated source
components, the structure of an optimal coding scheme changes
as the distortion level increases. Beyond these qualitative
conclusions, we provide analytical conditions for determining
the distortion ranges over which the optimality of the respective
constructions can be established.

The key to our analysis is a converse tailored to the symmetry
of the DSBS and the structure of Hamming distortion. Starting
from the WA sum-rate inequality, we introduce a one-parameter
family of remote sources, each taking at most three values, and
associate a reference measure with each possible reconstruction
pair. By expressing the relevant information quantities in terms
of posterior means and establishing suitable entropy inequalities,
we reduce the optimization over arbitrary local test channels
and reconstruction functions, for fixed remote-source and
reference-measure parameters and a fixed supporting slope, to
two scalar maximizations. Interestingly, these two maximizations
correspond precisely to the two BT coding constructions underlying
our achievable bound. This correspondence enables us to derive
necessary and sufficient conditions for our upper and lower
bounds to coincide without having to evaluate either bound
through its full optimization.

We further establish that whenever neither matching condition
holds, there is a strict gap between the two bounds derived in
this paper. The proof exploits the additional flexibility afforded
by a shared auxiliary random variable in the WA outer bound,
which allows the local test channels to vary in a coordinated
manner without revealing their joint choice directly to the
decoder. This result delineates the limitations of the present
converse. In particular, a strict gap between our two bounds
does not, by itself, imply the suboptimality of BT coding or a
strict separation between the full BT inner bound and the full
WA outer bound.

The remainder of this paper is organized as follows.
Section~\ref{sec:model} formulates the problem and reviews the
BT inner bound and the WA outer bound.
Section~\ref{sec:results} presents our upper and lower bounds on
the minimum sum rate and characterizes the conditions under which
they coincide. Section~\ref{sec:proofs} provides the proofs of
the main results and presents numerical illustrations, with two
auxiliary proofs deferred to the appendices.
Section~\ref{sec:conclusion} concludes the paper and discusses
open problems.

\emph{Notation.}
We use uppercase letters for random variables, lowercase letters
for their realizations, and calligraphic letters for their
alphabets. We write $X^n=(X_1,\ldots,X_n)$ and use $P_{XY}$ and
$P_{U|X}$ to denote joint and conditional probability laws,
respectively. Conditional quantities are evaluated only on events
of positive probability. The notation
$X\leftrightarrow S\leftrightarrow Y$ denotes a Markov chain.
We write $\Pr\{\cdot\}$ and $\E[\cdot]$ for probability and
expectation, respectively, and $\KL(P\Vert Q)$ for the relative
entropy of $P$ with respect to $Q$. All logarithms are natural.
Rates are measured in nats per source pair, and all information
quantities are measured in nats. We denote the binary entropy
function by
\[
h_{\mathrm b}(d)=-d\ln d-(1-d)\ln(1-d),
\qquad 0\le d\le 1,
\]
with the convention $0\ln 0=0$.
An overline on a set denotes its closure.

	\section{Problem Formulation and Single-Letter Bounds}\label{sec:model}
	\subsection{Source Model and Operational Rate Region}
	Let $\{(X_i,Y_i)\}_{i\ge1}$ be independent copies of a DSBS $(X,Y)$ with
	$\mathcal X=\mathcal Y=\{0,1\}$ and joint probability mass function
	\begin{equation}\label{eq:dsbs}
		P_{XY}(0,0)=P_{XY}(1,1)=\frac{1-p}{2},\quad
		P_{XY}(0,1)=P_{XY}(1,0)=\frac p2,
	\end{equation}
	where $p\in[0,1/2]$ is the crossover probability. For $p\in(1/2,1]$, replacing $(Y,\hat{Y})$ by
	$(1-Y,1-\hat{Y})$ changes the crossover probability
	from $p$ to $1-p$ while preserving both Hamming
	distortions. Hence the restriction to $p\leq 1/2$
	entails no loss of generality.
	
	\begin{figure}[t]
		\centering
		\includegraphics[width=.4\linewidth]{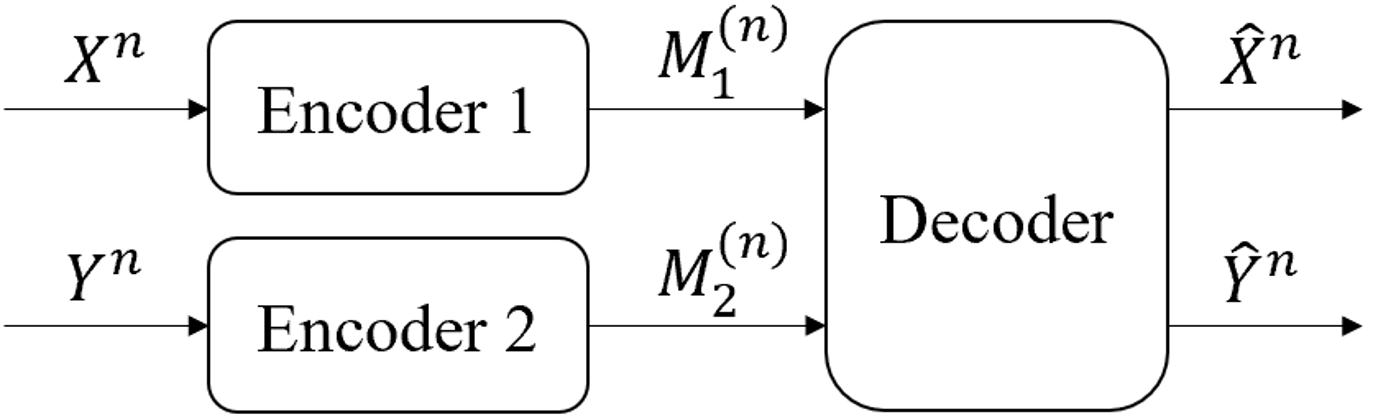}
		\caption{Two-terminal source coding problem.}
		\label{fig:twoterminal}
	\end{figure}
	As shown in Fig. \ref{fig:twoterminal}, the source components $\left\{X_i\right\}_{i\in\mathbb{Z}^+}$ and $\left\{Y_i\right\}_{i\in\mathbb{Z}^+}$ are observed at encoder 1 and 2, separately. The encoders compress their observed sources in a distributed manner. Then, the compressed indices are transmitted to a single decoder. The decoder reconstructs the sources subject to individual time-averaged Hamming distortion constraints.

	For a blocklength $n$, the two-terminal source code consists of two encoding functions
	\begin{equation}
		\begin{aligned}
			\varphi_1^{(n)}&:\{0,1\}^n\to\mathcal M_1^{(n)},\\
			\varphi_2^{(n)}&:\{0,1\}^n\to\mathcal M_2^{(n)},
		\end{aligned}
		\label{eq:operational-encoders}
	\end{equation}
	where $\mathcal M_1^{(n)}$ and $\mathcal M_2^{(n)}$ are finite
	index sets, and a decoding function
	\begin{equation}
		\psi^{(n)}:
		\mathcal M_1^{(n)}\times\mathcal M_2^{(n)}
		\to\{0,1\}^n\times\{0,1\}^n.
		\label{eq:operational-decoder}
	\end{equation}
	The encoder outputs and reconstruction blocks are
	\begin{equation}
		\begin{aligned}
			&M_1=\varphi_1^{(n)}(X^n),\ 
			M_2=\varphi_2^{(n)}(Y^n),\\
			&(\hat X^n,\hat Y^n)=\psi^{(n)}(M_1,M_2).
		\end{aligned}
		\label{eq:operational-reconstructions}
	\end{equation}

	\begin{define}
		A rate-distortion tuple $(R_1,R_2,D_X,D_Y)$ is \emph{strictly achievable} if, for some
		positive integer $n$, there exists a blocklength-$n$ code satisfying
		\[
			\frac1n\ln|\mathcal M_j^{(n)}|\le R_j,\qquad j=1,2,
		\]
		and
		\[
			\frac1n\sum_{i=1}^n\Pr\{X_i\ne\hat X_i\}\le D_X,\qquad
			\frac1n\sum_{i=1}^n\Pr\{Y_i\ne\hat Y_i\}\le D_Y.
		\]
		Let $\mathcal{RD}$ be the set of strictly achievable tuples. For prescribed distortion
		constraints $(D_X,D_Y)$, the operational rate region is
		\begin{equation}\label{eq:operational-rate-region}
			\R(D_X,D_Y)\coloneqq
			\{(R_1,R_2):(R_1,R_2,D_X,D_Y)\in\overline{\mathcal{RD}}\}.
		\end{equation}
	\end{define}

	For equal distortion constraints $D_X=D_Y=D$ with $0\le D\le1/2$, define the minimum sum rate by
	\begin{equation}\label{eq:Rdef}
		R(D)\coloneqq\min\{R_1+R_2:(R_1,R_2)\in\R(D,D)\}.
	\end{equation}
	Time-sharing shows that $\overline{\mathcal{RD}}$ is convex.
	The region in \eqref{eq:operational-rate-region} is closed and contains $(\ln2,\ln2)$, since
	both sequences can be sent uncoded. Hence the minimum in \eqref{eq:Rdef} is attained
	on the compact set $\R(D,D)\cap[0,2\ln2]^2$.

	For the analysis it is convenient to identify the bits $0,1$ with the signs $+1,-1$,
	respectively. Set
	\begin{equation}\label{eq:notation}
		k=1-2p,\qquad a=1-k,\qquad c_0=\frac{1+k}{2}=1-p,\qquad \rho=1-2D.
	\end{equation}
	Under this convention, $\E X=\E Y=0$ and $\E[XY]=k$. We call the quantity
	$\E[X\hat X]=1-2\Pr\{X\ne\hat X\}$ the reliability of the reconstruction of $X$,
	and use the analogous definition for $Y$. Both reliabilities must be at least $\rho$.

	A binary random variable with alphabet $\{+1,-1\}$ and mean $x$ has entropy $\ln 2-g(x)$, where
	\begin{equation}\label{eq:g}
		g(x)=\frac{(1+x)\ln(1+x)+(1-x)\ln(1-x)}2
		=\sum_{n=1}^{\infty}\frac{x^{2n}}{2n(2n-1)},\qquad -1\le x\le1.
	\end{equation}
	The series follows by integrating the power series for $\at x$ and taking limits at
	the endpoints. For $|x|<1$, we have
	\begin{equation}\label{eq:gidentities}
		g'(x)=\at x,\qquad g''(x)=\frac{1}{1-x^2},\qquad
		g(x)=x\at x+\tfrac12\ln(1-x^2).
	\end{equation}
	In particular, $g(1-2d)=\ln 2-h_{\mathrm b}(d)$
	for $0\le d\le 1$.

	\subsection{Berger--Tung Inner Bound}\label{sec:BT}
	In the BT scheme \cite{Berger,Tung}, each encoder quantizes its observation and
	sends the bin index of its description. The decoder recovers both descriptions jointly and uses
	them to reconstruct the two sources.

	\begin{define}\label{def:BT}
		Let $\Gamma_{\rm BT}$ be the set of tuples $\gamma=(U,V,Q,\hat x,\hat y)$,
		where $U,V,Q$ are random variables with alphabet size $|\mathcal U|,|\mathcal V|,|\mathcal Q|\le6$ and joint law
		\begin{equation}\label{eq:BTlaw}
			P_{XYUVQ}=P_{XY}P_QP_{U|XQ}P_{V|YQ},
		\end{equation}
		and $\hat x$ and $\hat y$ are deterministic reconstruction functions
		\begin{equation}\label{eq:reconstructions}
			\hat x:\mathcal U\times\mathcal V\times\mathcal Q\to\mathcal X,\qquad
			\hat y:\mathcal U\times\mathcal V\times\mathcal Q\to\mathcal Y.
		\end{equation}
		For each $\gamma\in\Gamma_{\rm BT}$, let $\mathcal{RD}_{\rm BT}(\gamma)$ be the set of
		nonnegative tuples $(R_1,R_2,D_X,D_Y)$ satisfying
		\begin{equation}\label{eq:BTregion}
			\begin{aligned}
				R_1&\ge I(X;U\mid V,Q),\\
				R_2&\ge I(Y;V\mid U,Q),\\
				R_1+R_2&\ge I(X,Y;U,V\mid Q),
			\end{aligned}
		\end{equation}
		and
		\begin{equation}\label{eq:distortions}
			\Pr\{X\ne\hat x(U,V,Q)\}\le D_X,\qquad
			\Pr\{Y\ne\hat y(U,V,Q)\}\le D_Y.
		\end{equation}
		Define
		\begin{align}
			\mathcal{RD}_{\rm BT}
			&\coloneqq\bigcup_{\gamma\in\Gamma_{\rm BT}}\mathcal{RD}_{\rm BT}(\gamma),
			\label{eq:BTunion}\\
			\R_{\rm BT}(D_X,D_Y)
			&\coloneqq\{(R_1,R_2):(R_1,R_2,D_X,D_Y)\in \mathcal{RD}_{\rm BT}\}.
			\label{eq:BTsection}
		\end{align}
	\end{define}

	The variable $Q$ specifies the pair of test channels and the reconstruction functions used
	in each time-sharing interval. We write $\hat X=\hat x(U,V,Q)$ and $\hat Y=\hat y(U,V,Q)$.


	\begin{proposition}[Berger--Tung inner bound]\label{prop:BT}
		For every nonnegative distortion pair $(D_X,D_Y)$,
		\begin{equation}\label{eq:BTinclusion}
			\R_{\rm BT}(D_X,D_Y)\subseteq\R(D_X,D_Y).
		\end{equation}
	\end{proposition}

	For each $\gamma\in\Gamma_{\rm BT}$, the joint distribution \eqref{eq:BTlaw} gives
	\[
		I(X,Y;U,V\mid Q)=I(X;U\mid V,Q)+I(Y;V\mid U,Q)+I(U;V\mid Q).
	\]
	Consequently, the sum-rate constraint in \eqref{eq:BTregion} can be met with equality.
	For example, one can take $R_1=I(X;U\mid Q)$ and $R_2=I(Y;V\mid U,Q)$.

	\subsection{Wagner--Anantharam Outer Bound}\label{sec:WA}
	Wagner and Anantharam \cite[Th.~1]{WA} obtained an outer bound by introducing a remote
	source that renders the encoder observations conditionally independent. We specialize their
	bound to the two-terminal problem with Hamming distortion.

	\begin{define}\label{def:WA}
		Let $\chi$ denote the set of finite-alphabet remote sources $S$ specified by joint
		laws $P_{SXY}$ with marginal \eqref{eq:dsbs} and $X\leftrightarrow S\leftrightarrow Y$.
		For each $S\in\chi$, let $\Gamma_{\rm WA}$ be the set of tuples
		$\gamma=(W,U,V,Q,\hat x,\hat y)$, where the auxiliary random variables are finite-valued,
		\begin{equation}\label{eq:WAlaw}
			P_{SXYWUVQ}=P_{SXY}P_{WQ}P_{U|XWQ}P_{V|YWQ},
		\end{equation}
		and the reconstruction functions are as in \eqref{eq:reconstructions}.
		Under the Markov coupling in \eqref{eq:WAlaw}, the same family of auxiliary channels
		can be used for every $S\in\chi$.

		For each $\gamma\in\Gamma_{\rm WA}$, let $\mathcal{RD}_{\rm WA}(S,\gamma)$ be the set of
		nonnegative tuples $(R_1,R_2,D_X,D_Y)$ satisfying
		\begin{equation}\label{eq:WAregion}
			\begin{aligned}
				R_1&\ge I(S;U\mid V,Q)+I(X;U\mid S,W,Q),\\
				R_2&\ge I(S;V\mid U,Q)+I(Y;V\mid S,W,Q),\\
				R_1+R_2&\ge I(S;U,V\mid Q)+I(X;U\mid S,W,Q)+I(Y;V\mid S,W,Q),
			\end{aligned}
		\end{equation}
		and the distortion constraints in \eqref{eq:distortions} evaluated under \eqref{eq:WAlaw}.
		Define
		\begin{align}
			\mathcal{RD}_{\rm WA}(S)
			&\coloneqq\bigcup_{\gamma\in\Gamma_{\rm WA}}\mathcal{RD}_{\rm WA}(S,\gamma),
			\label{eq:WAunion}\\
			\mathcal{RD}_{\rm WA}
			&\coloneqq\bigcap_{S\in\chi}\mathcal{RD}_{\rm WA}(S),
			\label{eq:WAintersection}\\
			\R_{\rm WA}(D_X,D_Y)
			&\coloneqq\{(R_1,R_2):(R_1,R_2,D_X,D_Y)\in\overline{\mathcal{RD}_{\rm WA}}\}.
			\label{eq:WAsection}
		\end{align}
	\end{define}

	Both local channels may depend on $W$. Averaging over $W$ can thus induce dependence
	between $U$ and $V$ given $(X,Y,Q)$. The decoder observes $(U,V,Q)$ and has no direct
	access to $W$. Deterministic reconstruction suffices since, for each $(u,v,q)$, choosing
	a most probable value of each source minimizes its conditional error probability.

	\begin{proposition}[Wagner--Anantharam outer bound]\label{prop:WA}
		For every nonnegative distortion pair $(D_X,D_Y)$,
		\begin{equation}\label{eq:WAinclusion}
			\R(D_X,D_Y)\subseteq\R_{\rm WA}(D_X,D_Y).
		\end{equation}
	\end{proposition}

	For equal distortions, \eqref{eq:Rdef}, \eqref{eq:BTinclusion}, and
	\eqref{eq:WAinclusion} give
	\begin{equation}\label{eq:inclusions}
		\inf_{(R_1,R_2)\in\R_{\rm WA}(D,D)}(R_1+R_2)
		\le R(D)\le
		\inf_{(R_1,R_2)\in\R_{\rm BT}(D,D)}(R_1+R_2).
	\end{equation}
	We bound the right-hand side by restricting the BT test channels and the left-hand side
	by using only the sum-rate constraint in \eqref{eq:WAregion}.

	\section{Main Results}\label{sec:results}
	We first consider $0<p<1/2$ and $0<D<1/2$. These assumptions are in force throughout the
	proofs unless otherwise specified. We give the boundary values at the end of this section.

	\subsection{An Achievable Sum Rate}
	We derive the inner bound of Proposition~\ref{prop:BT} for two choices of the
	test channels and reconstruction functions. For the first choice, the encoders use
	BSCs with independent noises and common input--output correlation $z$. The decoder sets
	$(\hat X,\hat Y)=(U,V)$, so that both reconstructions have reliability $z$.
	For the second choice, only the first encoder is active. It uses a BSC with input--output
	correlation $u$, and the decoder sets $\hat X=\hat Y=U$. The respective reliabilities
	are $u$ and $ku$. Exchanging the roles of the encoders half the time gives the common
	reliability $(1+k)u/2=c_0u$. We refer to this symmetrized construction as the one-encoder
	scheme.

	With the notation in \eqref{eq:notation}, the two sum rates are
	\begin{equation}\label{eq:branches}
		r_B(z)=2g(z)-g(kz^2),\qquad r_E(u)=g(u),\qquad 0\le z,u\le1.
	\end{equation}
	Substituting the distortion constraints $z=\rho$ and $u=\rho/c_0$, respectively, gives
	\begin{equation}\label{eq:branchesbits}
		\begin{aligned}
			B_p(D)
			&=r_B(\rho)=2g(\rho)-g(k\rho^2),
			&&0\le D\le 1/2,\\
			E_p(D)
			&=r_E(\rho/c_0)=g(\rho/c_0),
			&&p/2\le D\le 1/2.
		\end{aligned}
	\end{equation}
	The one-encoder scheme attains its minimum distortion $p/2$ at $u=1$.

	To account for time sharing, let $\mathcal G$ be the set of pairs of common reliability
	and sum rate given by
	\[
	\mathcal G=\{(z,r_B(z)):0\le z\le1\}\cup\{(c_0u,r_E(u)):0\le u\le1\}.
	\]
	Time sharing averages both coordinates. The lower boundary of $\operatorname{conv}(\mathcal G)$
	at reliability $\rho$ can be attained with at most two points of $\mathcal G$.
	Accordingly, define $\ub(D)$ by
	\begin{equation}\label{eq:uppermixture}
		\ub(D)=\min_{\substack{(x_j,y_j)\in\mathcal G,\ j=1,2,\ 0\le\theta\le1\\
				\theta x_1+(1-\theta)x_2=\rho}}
		\{\theta y_1+(1-\theta)y_2\}.
	\end{equation}

	For comparison with the converse, we also express this boundary in terms of supporting
	lines. A line $y=\lambda x-b$ of slope $\lambda\ge0$ lies below both curves if and only
	if $b\ge\max\{C_B(\lambda),C_E(\lambda)\}$, where
	\[
	\begin{aligned}
		C_B(\lambda)&=\max_{0\le z\le1}\{\lambda z-r_B(z)\},\\
		C_E(\lambda)&=\max_{0\le u\le1}\{c_0\lambda u-r_E(u)\}=\ln\cosh(c_0\lambda).
	\end{aligned}
	\]
	Maximizing the value of the line at $\rho$ gives the equivalent expression
	\begin{equation}\label{eq:upperdual}
		\ub(D)=\sup_{\lambda\ge0}\bigl\{\lambda\rho-\max\{C_B(\lambda),C_E(\lambda)\}\bigr\}.
	\end{equation}

	\begin{theorem}\label{thm:upper}
		For $0<p<1/2$ and $0<D<1/2$, the minimum sum rate satisfies
		\begin{equation}\label{eq:uppertheorem}
			R(D)\le\ub(D).
		\end{equation}
		The BT scheme attains $\ub(D)$ with a BSC at each active encoder and $|\mathcal Q|\le3$.
	\end{theorem}
	Section~\ref{sec:upperproof} proves Theorem~\ref{thm:upper} and the equivalence of
	\eqref{eq:uppermixture} and \eqref{eq:upperdual}. The bound on $|\mathcal Q|$ accounts
	for the two choices of the active encoder at a point on the one-encoder curve.

	\subsection{A Lower Bound on the Sum Rate}
	The sum-rate constraint in Proposition~\ref{prop:WA} separates the information about
	the remote source from the two conditional mutual informations associated with the local
	observations. We choose a family of remote sources for which both local terms involve
	the same function of a posterior mean.

	For $k\le t\le1$, let $S_t$ have distribution $\pi$ given by
	\begin{equation}\label{eq:remote}
		\Pr\{S_t=0\}=1-\frac kt,\qquad
		\Pr\{S_t=\sqrt t\}=\Pr\{S_t=-\sqrt t\}=\frac{k}{2t},
	\end{equation}
	and let $X$ and $Y$ be conditionally independent signs given $S_t$, with
	$\E[X\mid S_t]=\E[Y\mid S_t]=S_t$. Since $\E S_t=0$ and $\E S_t^2=k$, the signs are
	uniform and $\E[XY]=k$. Thus the marginal law is \eqref{eq:dsbs} and $S_t\in\chi$.
	Write $\pi_s=\Pr\{S_t=s\}$. For the local terms, define the even convex function
	$F_t$ on $[-1,1]$ and its convex conjugate at nonnegative arguments by
	\begin{equation}\label{eq:Ft}
		F_t(x)=g(x)-\frac kt g(\sqrt t x),\qquad
		F_t^*(c)=\max_{0\le u\le1}\{cu-F_t(u)\},\quad c\ge0.
	\end{equation}
	To bound $I(S_t;U,V\mid Q)$ from below, we associate a reference measure with each
	possible reconstruction pair. We impose symmetry under simultaneous sign reversal and interchange of the terminals
	by choosing
	\begin{equation}\label{eq:reference}
		q(s\mid h,h)=\pi_s e^{a_0+a_1sh+a_2s^2},\qquad
		q(s\mid h,-h)=\pi_s e^{b_0+b_2s^2},\qquad h\in\{-1,+1\}.
	\end{equation}
	Each measure is the same for all values of $(W,Q)$. Requiring its mass to be at
	most one imposes the following constraints on the five real coefficients.
	\begin{equation}\label{eq:norm}
		\left(1-\frac kt\right)e^{a_0}+\frac kt e^{a_0+ta_2}\cosh(\sqrt t a_1)\le1,\qquad
		\left(1-\frac kt\right)e^{b_0}+\frac kt e^{b_0+tb_2}\le1.
	\end{equation}
	For a supporting slope $\lambda\ge0$, set $M_A=a_0+ka_2$ and $M_D=b_0+kb_2$. Define
	\begin{equation}\label{eq:coeff}
		\begin{aligned}
			A&=\frac{\lambda-ka_1}{2},&
			B&=\frac{k\lambda-ka_1}{2},\\
			K&=\frac{M_D-M_A}{2},&
			\tau&=\frac{k\bigl(b_0-a_0+t(b_2-a_2)\bigr)}{2}.
		\end{aligned}
	\end{equation}
	Let $\mathcal C_t$ consist of all $(\lambda,a_0,a_1,a_2,b_0,b_2)$ satisfying
	$\lambda\ge0$, \eqref{eq:norm}, and
	\begin{equation}\label{eq:cone}
		A\ge|B|,\qquad K\ge\tau\ge0,\qquad K+B\ge0.
	\end{equation}
	The zero vector belongs to $\mathcal C_t$. For each feasible choice, the optimization
	over posterior means and reconstruction functions in Section~\ref{sec:lowerproof}
	reduces to two scalar maximizations. The first, $F_t^*(A+B)$ in \eqref{eq:Ft},
	corresponds to a common reconstruction. The second corresponds to separate reconstructions
	and is given by
	\begin{equation}\label{eq:Pt}
		L_t(A,\tau)=\max_{0\le v\le1}\{2Av+\tau v^2-2F_t(v)\}.
	\end{equation}
	The resulting lower bound $\lb(D)$ is defined by
	\begin{equation}\label{eq:lower}
		\lb(D)=
		\sup_{k\le t\le1}\ \sup_{(\lambda,a_0,a_1,a_2,b_0,b_2)\in\mathcal C_t}
		\left\{\lambda\rho+\frac{M_A+M_D}{2}
		-\max\{K+F_t^*(A+B),L_t(A,\tau)\}\right\}.
	\end{equation}

	\begin{theorem}\label{thm:lower}
		For $0<p<1/2$ and $0<D<1/2$, the minimum sum rate satisfies
		\begin{equation}\label{eq:lowertheorem}
			R(D)\ge\lb(D).
		\end{equation}
		For fixed $t$, the objective in \eqref{eq:lower} is concave on the convex set $\mathcal C_t$.
		The maximizing arguments $u$ in $F_t^*(A+B)$ and $v$ in $L_t(A,\tau)$ satisfy
		\begin{equation}\label{eq:scalarroots}
			F_t'(u)=A+B,\qquad F_t'(v)=A+\tau v.
		\end{equation}
		The first equation has a unique root in $[0,1)$, which is zero if and only if $A+B=0$.
			For $A>0$, the second equation has a unique root in $[0,1)$ and this root is positive.
			For $A=0$, its largest root in $[0,1)$ is the maximizer.
			The function $\lb(D)$ is convex and nonincreasing in $D$. The bound holds for arbitrary
			time-sharing in \eqref{eq:WAlaw}.
	\end{theorem}

	The proof in Section~\ref{sec:lowerproof} bounds the left-hand side of
	\eqref{eq:inclusions} from below. Whether the optimization in \eqref{eq:lower} gives
	the minimum sum rate in the full region $\R_{\rm WA}(D,D)$ for every $(p,D)$ remains open.

	\subsection{Necessary and Sufficient Conditions for Matching}
	We now compare the bounds in Theorems~\ref{thm:upper} and~\ref{thm:lower}. Each curve
	in \eqref{eq:branchesbits} gives a condition under which its sum rate is optimal.
	The conditions can be checked without computing the convex envelope in
	\eqref{eq:uppermixture} or solving the optimization in \eqref{eq:lower}.

	For the scheme with two BSCs, fix $0<z<1$. The slope of its rate curve with respect to
	reliability is $r_B'(z)=2\at z-2kz\at(kz^2)$. For $k\le t\le1$, define
	\begin{equation}\label{eq:Btestcoeff}
		\begin{aligned}
			c_t&=c_0 r_B'(z)-\frac{2k}{\sqrt t}\at(\sqrt t\,z),\\
			H_t&=2zF_t'(z)-2F_t(z)-(1+kz^2)\at(kz^2).
		\end{aligned}
	\end{equation}
	We write $\mathsf B(k,z)$ for the BSC condition
	\begin{equation}\label{eq:Btest}
		\exists\,t\in[k,1]\quad\text{such that}\quad
		c_t\ge0\quad\text{and}\quad H_t\ge F_t^*(c_t).
	\end{equation}
	In \eqref{eq:Btest}, only values of $t$ for which $c_t\ge0$ enter the second inequality.

	For the one-encoder scheme, fix $0<u<1$. Let $\ell(x)=(1-x)\ln(1-x)$ for
	$0\le x\le1$, with $\ell(1)=0$, and define
	\begin{equation}\label{eq:PE}
		\begin{aligned}
			\mathcal P(k,u,v)=&-\frac{2-k-kv^2}{4}\ln(1-u^2)+2ag(v)-\frac{a(k+2)}{1+k}v\at u
			+\frac{k\ell(v^2)-\ell(kv^2)}{2},\\
			\Delta_E(k,u)=&\min_{0\le v\le1}\mathcal P(k,u,v).
		\end{aligned}
	\end{equation}
	The minimum in \eqref{eq:PE} is attained at a unique $v_e=v_e(k,u)\in(0,1)$, as shown
	in Section~\ref{sec:matchingproof}. The one-encoder condition is $\Delta_E(k,u)\ge0$.
	At distortion $D$, this condition is evaluated at $u=\rho/c_0$ and requires $D>p/2$.

	To specify the intervals on which the two conditions hold near the distortion endpoints, let
	\begin{equation}\label{eq:B12}
		\begin{aligned}
			B_2(p)&=\sup\{d\in[0,1/2]\mid \mathsf B(k,1-2D)\ \text{for all }0<D<d\},\\
			B_1(p)&=\inf\{d\in[p/2,1/2]\mid
			\Delta_E(k,(1-2D)/c_0)\ge0\ \text{for all }d<D<1/2\}.
		\end{aligned}
	\end{equation}
	These definitions allow for additional intervals of equality away from the endpoints.
	Define the two crossover probabilities
	\begin{equation}\label{eq:p12}
		p_1=\frac{9-\sqrt{33}}{12},\qquad p_2=\frac13.
	\end{equation}

	\begin{theorem}\label{thm:matching}
		For $0<p<1/2$ and $0<D<1/2$,
		\begin{equation}\label{eq:matchset}
			\lb(D)=\ub(D)
			\quad\Longleftrightarrow\quad
			\mathsf B(k,\rho)\quad\text{or}\quad
			\bigl[\rho<c_0\ \text{and}\ \Delta_E(k,\rho/c_0)\ge0\bigr].
		\end{equation}
		In the first case, $\lb(D)=R(D)=\ub(D)=B_p(D)$. In the second case,
		$\lb(D)=R(D)=\ub(D)=E_p(D)$. If neither condition holds, then
		\begin{equation}\label{eq:strict}
			\lb(D)<\ub(D).
		\end{equation}

		For every fixed $0<p<1/2$, the BSC condition holds for all sufficiently small positive
		$D$. It holds for every $D\in(0,1/2)$ if and only if $p\ge p_2$.

		For each $0<u<1$, the function $\Delta_E(\cdot,u)$ has a unique zero $k_E(u)$
		in $(0,1)$ and satisfies
		\begin{equation}\label{eq:kE}
			\begin{aligned}
				\Delta_E(k,u)\ge0&\quad\Longleftrightarrow\quad k\ge k_E(u),\\
				k_E(u)&>\frac{\sqrt{33}-3}{6},\\
				\lim_{u\downarrow0}k_E(u)&=\frac{\sqrt{33}-3}{6},\qquad
				\lim_{u\uparrow1}k_E(u)=1.
			\end{aligned}
		\end{equation}
		The zero set of $\Delta_E$ in the $(p,D)$ plane is parametrized by
		\begin{equation}\label{eq:Eboundary}
			(p,D)=\left(\frac{1-k_E(u)}2,\frac{2-(1+k_E(u))u}{4}\right),
			\qquad 0<u<1.
		\end{equation}
		The endpoints in \eqref{eq:B12} satisfy
		\[
			B_1(p)<1/2\ \Longleftrightarrow\ p<p_1,\qquad
			B_2(p)=1/2\ \Longleftrightarrow\ p\ge p_2,\qquad
			\lim_{p\uparrow p_i}B_i(p)=1/2,\quad i=1,2.
		\]
	\end{theorem}

	Theorem~\ref{thm:matching} identifies the minimum sum rate on the set where our bounds
	coincide. In particular, for fixed $p$ and $D$ sufficiently close to $1/2$ from below,
	the one-encoder condition holds for $p<p_1$ and the BSC condition holds for $p\ge p_2$.
	For $p_1\le p<p_2$, the bounds differ throughout a left neighborhood of $1/2$.
	The strict inequality in \eqref{eq:strict} concerns the achievable
	bound in \eqref{eq:uppermixture} and the converse bound in \eqref{eq:lower}.
	In particular, it does not establish a strict separation
	between the minimum sum rates of the BT inner
	bound and the WA outer bound in \eqref{eq:inclusions}.
	The role of the individual rate constraints in this
	distinction is discussed in Section~\ref{sec:hidden}.

	\emph{Boundary cases.}
	At the endpoints of the source and distortion ranges we have
	\begin{equation}\label{eq:boundaryvalues}
		R(0)=\ln 2+h_{\mathrm b}(p),\qquad R(1/2)=0,\qquad
		R(D)|_{p=0}=g(\rho),\qquad R(D)|_{p=1/2}=2g(\rho).
	\end{equation}
	Slepian--Wolf coding \cite{SW} achieves $R(0)$. Conversely, if $d_X,d_Y$ are the two
	average symbol error probabilities, the binary Fano inequality and concavity of $h_{\mathrm b}$ give
	\[
	\frac{H(X^n,Y^n\mid M_1,M_2)}{n}
	\le h_{\mathrm b}(d_X)+h_{\mathrm b}(d_Y).
	\]
	Letting both error probabilities tend to zero gives the sum-rate lower bound
	$H(X,Y)=\ln 2+h_{\mathrm b}(p)$. Constant reconstructions suffice at $D=1/2$. For $p=0$,
	the two components coincide, so encoding either one attains the point-to-point
	rate--distortion bound. For $p=1/2$, each message is independent of the other source
	and its message. Applying the point-to-point converse to each component and adding
	the resulting bounds gives the last expression in \eqref{eq:boundaryvalues}, attained
	by independent coding.

\begin{figure}[!ht]
		\centering\includegraphics[width=\textwidth]{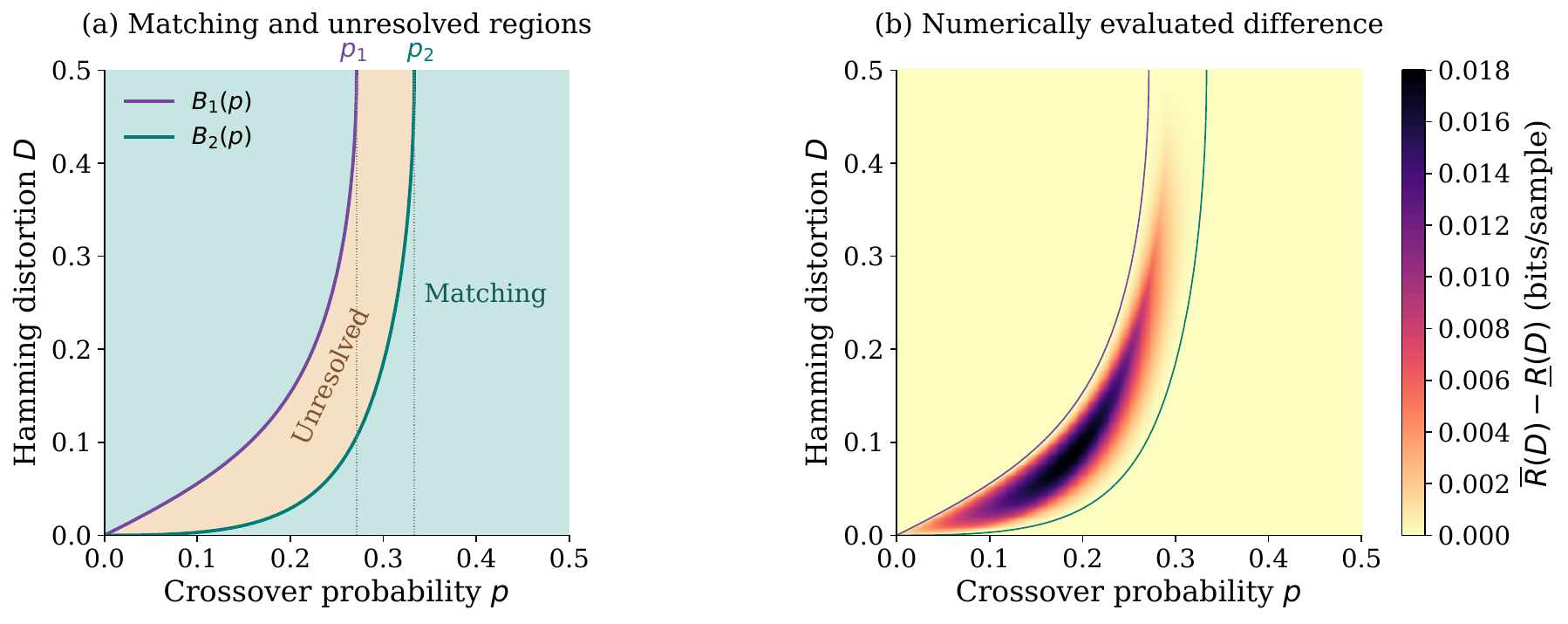}
		\caption{(a) Regions of equality (teal) and strict inequality (tan) in
		Theorem~\ref{thm:matching}. The curves $B_1$ and $B_2$ are defined in \eqref{eq:B12}.
		(b) Estimated difference $\ub(D)-\lb(D)$ in bits per source pair on a $401\times401$ grid.
		 Differences below $10^{-7}$ are shown as zero.}
		\label{fig:regions}
	\end{figure}

\begin{figure}[!ht]
		\centering\includegraphics[width=\textwidth]{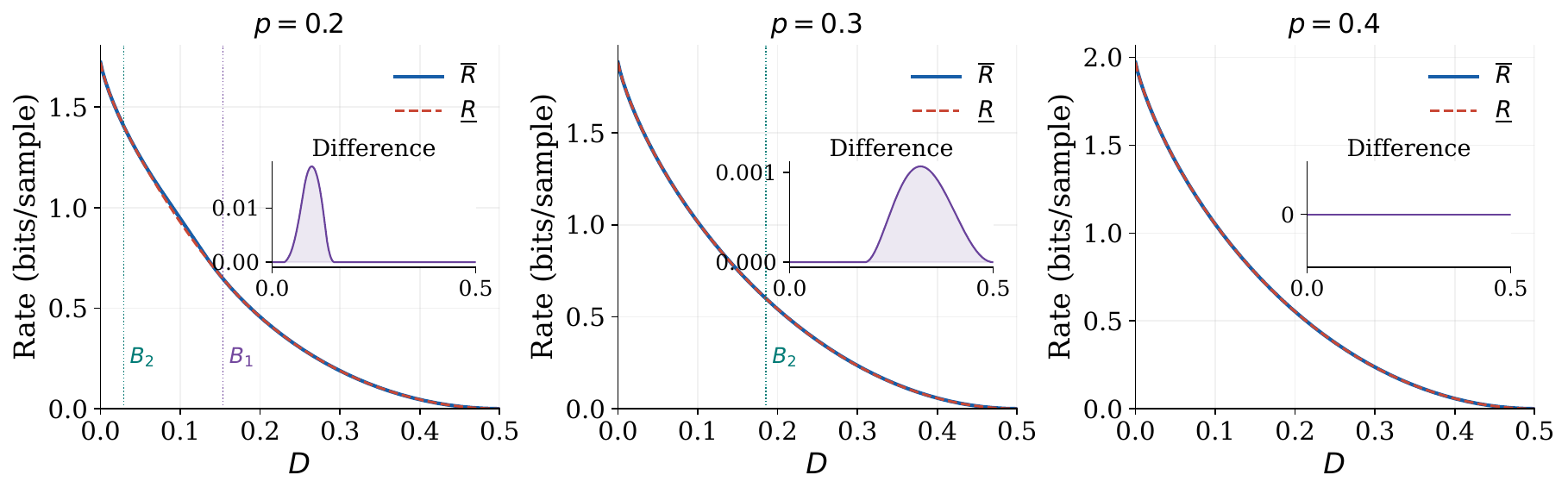}
		\caption{Upper bound \eqref{eq:uppermixture} (solid blue) and lower bound
		\eqref{eq:lower} (dashed red) as functions of $D$. The insets show the difference.
		The bounds agree near both endpoints for $p=0.2$, near zero for $p=0.3$, and
		throughout the distortion range for $p=0.4$.}
		\label{fig:RD}
	\end{figure}

	Fig.~\ref{fig:regions} illustrates the numerical evaluation of the
	matching conditions in (44) and the estimated
	difference between the two bounds.
	Fig.~\ref{fig:RD} gives examples for the three ranges of $p$
	determined by \eqref{eq:p12}.


	\section{Proofs}\label{sec:proofs}
	The two bounds admit a common description in terms of the slope $\lambda$ with respect to
	reliability. In the direct part, $\lambda$ specifies a supporting line of the achievable
	region. In the converse, it is the multiplier of the sum of the two distortions. We use
	this relation in Section~\ref{sec:matchingproof} to compare the bounds.
	\subsection{Proof of Theorem~\ref{thm:upper}}\label{sec:upperproof}
	We evaluate the sum-rate constraint in \eqref{eq:BTregion} for the two constructions
	of Section~\ref{sec:results}. We then show that at most two points on the resulting
	curves suffice to attain \eqref{eq:uppermixture}.

	\emph{Two active encoders.}
	Let $Q$ be constant and set $U=XN_1$ and $V=YN_2$, where $N_1$ and $N_2$ are independent
	signs of mean $z$, independent of $(X,Y)$. The choice $(\hat X,\hat Y)=(U,V)$ gives
	\[
		D_X=D_Y=\Pr\{N_1=-1\}=\Pr\{N_2=-1\}=\frac{1-z}{2}.
	\]
	The descriptions are uniform signs with $\E[UV]=\E[XY]\E[N_1]\E[N_2]=kz^2$.
	Consequently, $I(U;V)=g(kz^2)$ and
	$I(X;U)=I(Y;V)=g(z)$. By \eqref{eq:BTlaw} with constant $Q$,
	\begin{equation}\label{eq:Bach}
		\begin{aligned}
			I(X,Y;U,V)
			&=H(U,V)-H(U\mid X)-H(V\mid Y)\\
			&=I(X;U)+I(Y;V)-I(U;V)\\
			&=2g(z)-g(kz^2)=r_B(z).
		\end{aligned}
	\end{equation}
	The correlation between the descriptions thus reduces
	the sum rate by $I(U;V)=g(kz^2)$. At $z=1-2D$,
	we obtain $r_B(z)=B_p(D)$ by \eqref{eq:branchesbits}.
	
	\emph{One active encoder.}
	Let $N$ be a sign of mean $u$, independent of $(X,Y)$. When only encoder~1 is
	active, take $U=XN$, let $V$ be constant, and set $\hat X=\hat Y=U$. Then
	\[
	\E[XU]=u,\qquad \E[YU]=\E[XY]\,\E[N]=ku.
	\]
	Since $V$ is constant and $U$ is conditionally independent of $Y$ given $X$,
	\[
	I(X,Y;U,V)=I(X;U)=g(u).
	\]
	When only encoder~2 is active, take $U$ constant, $V=YN$, and $\hat X=\hat Y=V$.
	This interchanges the reliabilities and preserves the sum rate.
	Let $Q$ select the active encoder with equal probabilities, independently of $(X,Y,N)$.
	Averaging over $Q$ gives
	\begin{equation}\label{eq:Each}
		\begin{aligned}
			D_X=D_Y&=\tfrac12\left(\frac{1-u}{2}+\frac{1-ku}{2}\right)=\frac{1-c_0u}{2},\\
			I(X,Y;U,V\mid Q)&=\tfrac12 I(X;U\mid Q=1)+\tfrac12 I(Y;V\mid Q=2)=g(u)=r_E(u).
		\end{aligned}
	\end{equation}
	Since $c_0=1-p$, the common distortion in \eqref{eq:Each} is
	$D=p/2+(1-p)(1-u)/2$. Its minimum is $p/2$. For $p/2\le D\le 1/2$, we have $u=\rho/c_0$,
	so $r_E(u)=g(\rho/c_0)=E_p(D)$ by \eqref{eq:branchesbits}.

	\Needspace{5\baselineskip}
	\emph{Time sharing.}
	The constructions in Table~\ref{tab:channels} have equal distortions at the two terminals.
	This property is preserved under time sharing.

	\begin{table}[!ht]
		\centering\small
		\caption{Test channels, common reliability, and sum rate for the constructions in \eqref{eq:uppermixture}.}\label{tab:channels}
		\begin{tabularx}{\linewidth}{@{}lYYcc@{}}
			\toprule
			Scheme & Local auxiliaries & Reconstruction and time sharing & Reliability & Sum rate (nats)\\
			\midrule
			Two encoders & $U=XN_1$, $V=YN_2$ & $(U,V)$ with constant $Q$ & $z$ & $r_B(z)$\\[3pt]
			One encoder & $U=XN$, $V$ constant, or the roles reversed & Reconstruct both sources from the active description. Exchange the encoders half the time. & $c_0u$ & $g(u)$\\[3pt]
			Time sharing & Channels at two points of $\mathcal G$ & Use the respective decoders with probabilities $\theta$ and $1-\theta$. & $\theta x_1+(1-\theta)x_2$ & $\theta y_1+(1-\theta)y_2$\\
			\bottomrule
		\end{tabularx}
	\end{table}

	By Carath\'eodory's theorem, each point in
	$\operatorname{conv}(\mathcal G)\subseteq\mathbb R^2$
	can be expressed as a convex combination of at most
	three points of $\mathcal G$. Choose such a
	representation with points $(x_i,y_i)\in\mathcal G$
	and weights $\theta_i\ge 0$ summing to one.
	For each one-encoder point, split its weight equally between the two choices of active encoder.
	Let $Q$, independent of $(X,Y)$, specify both the point and the encoder configuration.
	Since each point requires at most two encoder
	configurations, this construction satisfies
	$|\mathcal Q|\le 6$, as required in Definition~\ref{def:BT}.
	Averaging as in \eqref{eq:Each} gives
	\[
	\E[X\hat X]=\E[Y\hat Y]=\sum_i\theta_i x_i,\qquad
	I(X,Y;U,V\mid Q)=\sum_i\theta_i y_i.
	\]
	By Proposition~\ref{prop:BT}, each point of $\operatorname{conv}(\mathcal G)$ therefore
	gives an achievable sum rate at the corresponding common reliability.

	It suffices to consider points with reliability exactly $\rho$. Indeed, if $(x,y)$
	is in the convex hull and $x>\rho$, time sharing with $(0,0)\in\mathcal G$ gives
	$(\rho,\rho y/x)$ at no larger rate. This also shows that the lower boundary of the
	convex hull is nondecreasing.

	\Needspace{5\baselineskip}
	\emph{Lower convex envelope.}
	Since $\mathcal G$ is compact, its convex hull is compact. The lower boundary is the
	graph of a finite, nondecreasing convex function on $[0,1]$. For $0<\rho<1$ it admits
	a supporting line $y=\lambda x-b$ with $0\le\lambda<\infty$.

	Express the boundary point at $\rho$ as a convex combination of points
	$(x_i,y_i)\in\mathcal G$ with weights $\theta_i$. Since the line supports the convex hull,
	\[
	0=\sum_i\theta_i y_i-(\lambda\rho-b)
	=\sum_i\theta_i(y_i-\lambda x_i+b).
	\]
	Every summand is nonnegative, so every point with positive weight lies on the line.

	If the boundary point belongs to $\mathcal G$, one operating point suffices.
	Otherwise, since $\sum_i\theta_i x_i=\rho$, two contacts satisfy $x_1<\rho<x_2$.
	The segment joining them lies in the hull and on the supporting line, hence on the lower
	boundary. Taking $\theta=(x_2-\rho)/(x_2-x_1)$ gives
	\[
	\theta x_1+(1-\theta)x_2=\rho,\qquad
	\theta y_1+(1-\theta)y_2=\lambda\rho-b.
	\]
	This proves \eqref{eq:uppermixture}. The preceding time-sharing construction now
	gives \eqref{eq:uppertheorem}.

	To bound $|\mathcal Q|$, observe that the function $x\mapsto g(x/c_0)$ is strictly
	convex on $[0,c_0]$. A supporting line can therefore meet the one-encoder curve at
	most once. Two points on the BSC curve require only two values of $Q$. If one point
	is on each curve and the BSC point has weight $\theta$, the probabilities of using
	both encoders, only encoder~1, and only encoder~2 are
	\[
	\theta,\qquad \frac{1-\theta}{2},\qquad \frac{1-\theta}{2},
	\]
	respectively. This includes the single-point cases and proves that $|\mathcal Q|\le3$ suffices.

	\Needspace{5\baselineskip}
	\emph{Supporting-line representation.}
	For a fixed slope $\lambda\ge0$, the condition that $y=\lambda x-b$ lie below both
	curves is equivalent to
	\[
	b\ge\max_{(x,y)\in\mathcal G}(\lambda x-y)
	=\max\{C_B(\lambda),C_E(\lambda)\}.
	\]
	Since $g'(u)=\at u$ is strictly increasing, the maximizer of $c_0\lambda u-g(u)$ is
	$u=\tanh(c_0\lambda)$. Substitution in \eqref{eq:gidentities} gives
	\begin{equation}\label{eq:conjugateg}
		C_E(\lambda)=\max_{0\le u\le1}\{c_0\lambda u-g(u)\}
		=-\tfrac12\ln\bigl(1-\tanh^2(c_0\lambda)\bigr)=\ln\cosh(c_0\lambda).
	\end{equation}
	Every such line lies below the convex hull. Taking the smallest admissible $b$ gives
	\[
	\ub(D)\ge\lambda\rho-\max\{C_B(\lambda),C_E(\lambda)\}.
	\]
	Equality holds for the supporting slope at $\rho$. Taking the supremum over $\lambda\ge0$ proves \eqref{eq:upperdual}.

	\Needspace{5\baselineskip}
	\emph{Common supporting line.}
	For the proof of Theorem~\ref{thm:matching}, suppose a supporting line
	$y=\lambda x-b$ meets both curves at interior points $(z,r_B(z))$ and $(c_0u,g(u))$,
	where $0<z,u<1$. Then
	\[
	r_B(x)\ge\lambda x-b,\qquad g(v)\ge c_0\lambda v-b,\qquad 0\le x,v\le1.
	\]
	Equality holds at $x=z$ and $v=u$, respectively, so
	\[
		\lambda z-r_B(z)=c_0\lambda u-g(u)=b.
	\]
	Both differences from the supporting line have an interior minimum of zero. Thus
	\[
	\lambda=r_B'(z)=\frac{g'(u)}{c_0}.
	\]
	Differentiating $r_B(z)=2g(z)-g(kz^2)$ and using \eqref{eq:gidentities} and \eqref{eq:conjugateg}, we obtain
	\begin{equation}\label{eq:contacts}
		\begin{aligned}
			\lambda&=2\{\at z-kz\at(kz^2)\},\\
			u&=\tanh(c_0\lambda),\\
			\lambda z-r_B(z)&=\ln\cosh(c_0\lambda).
		\end{aligned}
	\end{equation}
	The contact conditions in \eqref{eq:contacts} ensure support of the one-encoder
	curve by \eqref{eq:conjugateg}. For global support of the BSC curve one must also verify
	\[
	\lambda z-r_B(z)=\max_{0\le x\le1}\{\lambda x-r_B(x)\}=C_B(\lambda).
	\tag*{$\square$}
	\]

	\subsection{Proof of Theorem~\ref{thm:lower}}\label{sec:lowerproof}
	Fix a remote source $S_t$. The two local terms of the WA sum-rate constraint are
	conditional on $(W,Q)$, whereas the remote term is conditional on $Q$ alone.
	We first derive a lower bound on the remote term that can be averaged over $(W,Q)$.
	We then minimize the resulting expression over the local channels and the decoder for
	each fixed value of $(W,Q)$. Table~\ref{tab:remotes} summarizes the choices of remote
	source and reference measure used here and in Section~\ref{sec:matchingproof}.

	\subsubsection{Representation in terms of posterior means}
	Let $k\le t\le1$. For a tuple in Definition~\ref{def:WA} with $S=S_t$, denote the
	right-hand side of the sum-rate constraint in \eqref{eq:WAregion} by
	\[
		\mathcal I_t=I(S_t;U,V\mid Q)+I(X;U\mid S_t,W,Q)+I(Y;V\mid S_t,W,Q).
	\]
	The posterior means associated with the two local channels are
	\begin{equation}\label{eq:posteriors}
		r=\E[X\mid U,W,Q],\qquad s=\E[Y\mid V,W,Q].
	\end{equation}
	For fixed $(W,Q)=(w,q)$, use $\E_\times$ for expectation under the product of the
	conditional marginals $P_{U|WQ}P_{V|WQ}$ evaluated at $(w,q)$. Under this law, the variables $r$ and $s$ in
	\eqref{eq:posteriors} are independent, take values in $[-1,1]$, and have mean zero.
	Unsubscripted expectations in this subsection refer to the actual joint law.

	Since $X$ is a uniform sign given $(W,Q)$, Bayes' rule gives
	$P_{U|X=x,WQ}/P_{U|WQ}=1+xr$ on the output support. The corresponding ratio for
	the other channel is $1+ys$. Averaging the product of these ratios under $P_{XY}$
	and $P_{XY|S_t}$, respectively, gives
	\begin{equation}\label{eq:densities}
		\frac{P_{UV|WQ}}{P_{U|WQ}P_{V|WQ}}=1+krs,\qquad
		\frac{P_{UV|S_t,WQ}}{P_{U|WQ}P_{V|WQ}}=(1+S_t r)(1+S_t s).
	\end{equation}
	Conversely, given a probability law $\mu$ of mean zero on $[-1,1]$, the kernel
	$P_{U|X=x}(du)=(1+xu)\mu(du)$ induces the output law $\mu$ with posterior mean $u$
	at output $u$. We may thus allow arbitrary mean-zero laws when deriving a lower bound.
	The extremizers in Lemma~\ref{limits:thm:twotest} have finite support.

	For the first local term, \eqref{eq:g} gives $I(X;U\mid W,Q)=\E g(r)$.
	The identity $P_{U|S_t=\sigma,WQ}/P_{U|WQ}=1+\sigma r$ also gives
	\[
		I(S_t;U\mid W,Q)
		=\E\left[\sum_{\sigma:\pi_\sigma>0}\pi_\sigma(1+\sigma r)\ln(1+\sigma r)\right]
		=\frac kt\,\E g(\sqrt t\,r).
	\]
	The Markov chain $S_t\leftrightarrow X\leftrightarrow U$ given $(W,Q)$ gives
	$I(X;U\mid S_t,W,Q)=I(X;U\mid W,Q)-I(S_t;U\mid W,Q)$.
	Applying the same argument to $V$ yields
	\begin{equation}\label{eq:localinfo}
		I(X;U\mid S_t,W,Q)=\E F_t(r),\qquad I(Y;V\mid S_t,W,Q)=\E F_t(s).
	\end{equation}

	The remote information term is $I(S_t;U,V\mid Q)$. Revealing $W$ to the decoder would
	increase this term by $I(S_t;W\mid U,V,Q)$, since $S_t$ is independent of $(W,Q)$.
	Instead, we use the same reference measures \eqref{eq:reference} for all values of
	$(W,Q)$ to obtain a lower bound that can be averaged over these variables.
	By \eqref{eq:norm}, the mass $Z(h_1,h_2)=\sum_{s_0}q(s_0\mid h_1,h_2)$ lies in $(0,1]$.
	For each $(U,V,Q)$, the decoder fixes $(h_1,h_2)=(\hat X,\hat Y)$.
	Writing $P=P_{S_t|U,V,Q}$ and $q=q(\cdot\mid h_1,h_2)$ at that output, we have
	\[
		\sum_{\sigma:\pi_\sigma>0}P(\sigma)\ln\frac{P(\sigma)}{q(\sigma)}
		=\KL(P\Vert q/Z)-\ln Z\ge0.
	\]
	Averaging this inequality and using $P_{S_t|Q}=\pi$ yields
	\begin{equation}\label{eq:variational}
		I(S_t;U,V\mid Q)\ge \E\ln\frac{q(S_t\mid \hat X,\hat Y)}{\pi_{S_t}}.
	\end{equation}
	The right-hand side is the expectation of a fixed function of $(S_t,\hat X,\hat Y)$.
	We can therefore condition on $(W,Q)$ when computing it.

	Under the actual law, the conditional means of $X$ and $Y$ given $(U,V,W,Q)$ are
	$(r+ks)/(1+krs)$ and $(s+kr)/(1+krs)$, respectively, by Bayes' rule. The denominator
	is at least $1-k>0$ and cancels the density in \eqref{eq:densities} when we pass to
	the product law. Hence the errors $d_X=\Pr\{X\ne\hat X\}$ and $d_Y=\Pr\{Y\ne\hat Y\}$
	satisfy
	\begin{equation}\label{eq:distposterior}
		d_X+d_Y=1-\tfrac12\E_{W,Q}\E_\times\bigl[(r+ks)h_1+(s+kr)h_2\bigr].
	\end{equation}
	To combine the information and distortion terms, first average the log ratio in
	\eqref{eq:variational} over the remote source. The second density in \eqref{eq:densities},
	symmetry of $\pi$, and the moments $\E S_t^2=k$, $\E S_t^4=kt$ give
	\[
	\begin{aligned}
		&\sum_{\sigma:\pi_\sigma>0}\pi_\sigma(1+\sigma r)(1+\sigma s)
			\ln\frac{q(\sigma\mid h_1,h_2)}{\pi_\sigma}\\
		&\qquad =
		\begin{cases}
			M_A+ka_1(r+s)h_1+k(a_0+ta_2)rs,& h_1=h_2,\\
			M_D+k(b_0+tb_2)rs,& h_1=-h_2.
		\end{cases}
	\end{aligned}
	\]
	Use $\mathbf 1\{h_1=h_2\}=(1+h_1h_2)/2$ and
	$h_1\mathbf 1\{h_1=h_2\}=(h_1+h_2)/2$. The term proportional to $rs$ alone
	vanishes since $\E_\times[rs]=0$. The coefficient of $h_1h_2$ is $-K-\tau rs$.
	Combining the remaining terms with \eqref{eq:localinfo} and \eqref{eq:distposterior}
	gives, for any $\lambda\ge0$,
	\begin{equation}\label{eq:master}
		\mathcal I_t+\lambda(d_X+d_Y)
		\ge \lambda+\frac{M_A+M_D}{2}+\E_{W,Q}[\J],
	\end{equation}
	where, at each $(W,Q)$,
	\begin{equation}\label{limits:eq:functional}
		\J=\E_\times\bigl[F_t(r)+F_t(s)-A(rh_1+sh_2)-B(sh_1+rh_2)-(K+\tau rs)h_1h_2\bigr].
	\end{equation}
	Here $A,B,K,\tau$ are given by \eqref{eq:coeff}. The penalty in \eqref{eq:master}
	applies to $d_X+d_Y$ after averaging over $(W,Q)$. In particular, the two distortion
	constraints need not hold separately for each $(w,q)$.

	\subsubsection{Two entropy inequalities}
	To bound $\J$ uniformly over the local channels, we will reduce each posterior law
	to one with at most two mass points. Lemma~\ref{lem:entropy} treats a common
	reconstruction and bounds the effect of an asymmetric posterior law.
	Lemma~\ref{limits:lem:domination} handles a decoder whose two reconstructions disagree
	at exactly one of the four output pairs. In the next three lemmas we work under the
	product law and omit the subscript $\times$.

	It is convenient to replace $F_t$ by the more general function
	\begin{equation}\label{limits:eq:Fnu}
		F(x)=g(x)-\E g(\sqrt T x)
		=\sum_{n\ge1}\frac{1-\E T^n}{2n(2n-1)}x^{2n},\qquad
		0\le T\le1,\quad \E T=k<1.
	\end{equation}
	Taking $T=S_t^2$ recovers $F_t$. Since $1-\E T^n\ge1-k>0$, all coefficients are positive.
	Hence $F''(x)\ge1-k$ for $|x|<1$, and $x\mapsto F(\sqrt x)$ is increasing and convex on $[0,1]$.
	In the next lemmas, $\J$ denotes \eqref{limits:eq:functional} with $F_t$ replaced by $F$,
	and $F^*(c)=\max_{0\le x\le1}\{cx-F(x)\}$ for $c\ge0$.

	\begin{lemma}\label{lem:entropy}
		Let $F$ be given by \eqref{limits:eq:Fnu}. For independent mean-zero random variables $r,s\in[-1,1]$ and for any $b\in(-1,1)$, $m\in[0,1-|b|]$, and $x\in[0,1]$,
		\begin{align}
			\E F(r)+\E F(s)&\ge F(\E|r+s|),\qquad \E|r+s|\le1,\label{limits:eq:commonentropy}\\
			\Phi_b(m)+F(x)&\ge F(m+|b|x),\label{limits:eq:bias}
		\end{align}
		where
		\begin{equation}\label{eq:Phi}
			\Phi_b(m)=\frac{1+b}{2}F\!\left(\frac{m}{1+b}\right)+\frac{1-b}{2}F\!\left(\frac{m}{1-b}\right).
		\end{equation}
	\end{lemma}
	\begin{proof}
		To prove \eqref{limits:eq:commonentropy}, consider two observations of a single
		uniform sign $Z$. By the construction following \eqref{eq:densities}, we can generate
		$U'$ and $V'$ independently given $Z$ so that their individual posterior means have
		the respective laws of $r$ and $s$. Pass $Z$ through a BSC of correlation
		$q\in[0,1]$ to obtain $C$, independently of $(U',V')$ given $Z$. Denote expectation
		under this joint law by $\E_{\rm j}$.

		For each observation $L$ among $U'$, $V'$, and $(U',V')$, let $m_L=\E_{\rm j}[Z\mid L]$.
		Since $C\leftrightarrow Z\leftrightarrow L$ and $\E_{\rm j}[C\mid L]=qm_L$, we have
		\[
			I(Z;L\mid C)=I(Z;L)-I(C;L)=\E_{\rm j} G_q(m_L),
			\qquad G_q(x)=g(x)-g(qx).
		\]
		Conditional independence given $(Z,C)$ gives
		\[
			I(Z;U'\mid C)+I(Z;V'\mid C)-I(Z;U',V'\mid C)=I(U';V'\mid C)\ge0.
		\]
		The joint output density relative to the product of the marginals is $1+rs$.
		The joint posterior mean is $m=(r+s)/(1+rs)$ wherever this density is positive.
		On the zero-density set, $r+s=0$, so we may set $m=0$ there. Thus
		$\E_{\rm j}|m|=\E|r+s|\le1$. By \eqref{eq:g}, $G_q$ is even and convex. Hence
		\[
			\E[G_q(r)+G_q(s)]\ge \E_{\rm j}G_q(|m|)\ge G_q(\E|r+s|).
		\]
		Averaging over $q=\sqrt T$ proves \eqref{limits:eq:commonentropy}.

		For \eqref{limits:eq:bias}, we use the log-sum inequality to compare derivatives
		and then integrate. Since $\Phi_b=\Phi_{-b}$, we may assume $b\ge0$.
		Write $p_\pm=(1\pm b)/2$ and $u_\pm=m/(1\pm b)$, so
		$0\le u_+\le u_-\le1$ and $p_+u_+=p_-u_-=m/2$.
		First suppose $x,u_-<1$. Consider the probability vector
		\begin{equation*}
			\begin{aligned}
				(P_1,P_3)&=\tfrac{p_+}{2}\big((1+u_+)(1+x),(1-u_+)(1-x)\big),\\
				(P_2,P_4)&=\tfrac{p_-}{2}\big((1+u_-)(1-x),(1-u_-)(1+x)\big).
			\end{aligned}
		\end{equation*}
		The cross terms cancel because $p_+u_+=p_-u_-$. With $d=m+bx$, the first two entries
		sum to $(1+d)/2$ and the last two to $(1-d)/2$. The vector
		$\widetilde P=(P_3,P_4,P_1,P_2)$ interchanges these sums. Applying the log-sum inequality
		to the two groups and using $\ln[(1+y)/(1-y)]=2\at y$ gives
		\begin{align*}
			d\at d&\le\tfrac12\KL(P\Vert\widetilde P)\\
			&=p_+(u_++x)(\at u_++\at x)+p_-(u_--x)(\at u_--\at x)\\
			&=p_+u_+\at u_++p_-u_-\at u_-+x\at x
				+x(p_+\at u_+-p_-\at u_-)\\
			&\le p_+u_+\at u_++p_-u_-\at u_-+x\at x.
		\end{align*}
		The last step follows because $\at(y)/y$ is increasing on $(0,1)$ and
		$p_+u_+=p_-u_-$. For $m=0$ the cross term vanishes.

		Replace $(m,x)$ by $(qm,qx)$, which scales $d,u_+,u_-$ by $q$ as well.
		Divide by $q$ and integrate from $q_0$ to $1$. Each term uses
		$\int_{q_0}^1 y\at(qy)\,dq=g(y)-g(q_0y)$, with the integrand extended continuously
		at zero. Averaging over $q_0=\sqrt T$ gives \eqref{limits:eq:bias}.
		Continuity extends the result to $x=1$ or $u_-=1$.
	\end{proof}

	The next lemma compares the cost of two asymmetric posterior laws with that of
	a mixture of one common reconstruction and two separate reconstructions.
	Only convexity in the squared argument is needed for this comparison, together
	with monotonicity and the normalization at zero.

	\begin{lemma}\label{limits:lem:domination}
		Let $F(x)=f(x^2)$, where $f$ is increasing and convex on $[0,1]$ and $f(0)=0$.
		For $0\le\alpha\le1/2$ and $0\le\beta\le1$, consider the mean-zero laws
		\[
			\begin{array}{c|cc}
				\text{Value}& r&-\alpha r/(1-\alpha)\\
				\text{Probability}&\alpha&1-\alpha
			\end{array}
			\qquad
			\begin{array}{c|cc}
				\text{Value}&(1-\beta)h/\beta&-h\\
				\text{Probability}&\beta&1-\beta .
			\end{array}
		\]
		Assume $r,h\in[0,1]$ and $(1-\beta)h\le\beta$. In any term with zero weight we take
		the corresponding argument to be zero. Set
		\begin{equation*}
			\delta=2\alpha(1-\beta),\qquad \theta=1-\delta,\qquad
			w=\frac{2\alpha\beta r}{\theta},\qquad v=\frac{r+h}{2}.
		\end{equation*}
		Then
		\begin{equation}\label{limits:eq:domination}
			\alpha F(r)+(1-\alpha)F\!\left(\frac{\alpha r}{1-\alpha}\right)
			+(1-\beta)F(h)+\beta F\!\left(\frac{(1-\beta)h}{\beta}\right)
			\ge \theta F(w)+2\delta F(v),
		\end{equation}
		where $w=0$ if $\theta=0$.
	\end{lemma}
	The proof is given in Appendix~\ref{app:domination}.

	\subsubsection{Minimization over posterior laws and reconstructions}
	We show that the minimum of $\J$ is attained by one of two choices. In the first,
	one posterior mean is zero and both reconstructions use the other observation. In the
	second, the two posterior means have the same constant magnitude and each reconstruction
	uses its own observation. We call the corresponding inequalities the common and pair
	tests, respectively.

	\begin{lemma}\label{limits:thm:twotest}
		Let $F$ be as in \eqref{limits:eq:Fnu}, and suppose $(A,B,K,\tau)$ satisfies
		\eqref{eq:cone}. For a real number $H$, the inequality $\J\ge-H-K$ holds for all
		independent mean-zero random variables $r,s\in[-1,1]$ and all jointly distributed
		signs $h_1,h_2$ with arbitrary conditional law given $(r,s)$ if and only if
		\begin{align}
			H&\ge F^*(A+B),\label{limits:eq:common-test}\\
			H+K+2F(v)-2Av-\tau v^2&\ge0,\qquad 0\le v\le1.\label{limits:eq:pair-test}
		\end{align}
		Equivalently,
		\begin{equation}\label{eq:twoinf}
			\inf\J=-\max\Bigl(K+F^*(A+B),\ \max_{0\le v\le1}\bigl\{2Av+\tau v^2-2F(v)\bigr\}\Bigr).
		\end{equation}
	\end{lemma}
	\begin{proof}
		\emph{Necessity.}
		To obtain the common test, take a uniform sign $h$ and set $r=xh$, $s=0$, and $h_1=h_2=h$.
		Then $\J=F(x)-(A+B)x-K$. To obtain the pair test, take independent equiprobable signs
		$h_1,h_2$ and put $r=vh_1$, $s=vh_2$. Then $\J=2F(v)-2Av-\tau v^2$.
		At zero magnitude one can retain the independent output signs, which carry no source
		information. Requiring $\J\ge-H-K$ in both configurations gives
		\eqref{limits:eq:common-test} and \eqref{limits:eq:pair-test}.

		\emph{Reduction to binary posterior laws.}
		For sufficiency, fix the marginal laws of $r$ and $s$. Conditional on $(r,s)$, the
		integrand in \eqref{limits:eq:functional} can take at most four values, one for each
		choice of the two signs. Its minimum is attained by a deterministic choice of signs
		and is continuous in $(r,s)$. The expectation of this minimum is linear in either
		marginal law when the other is fixed.

		The mean-zero probability laws on $[-1,1]$ form a compact convex set in the weak
		topology. For each fixed marginal, the set of minimizing laws for the other marginal
		is a nonempty compact face. By the Krein--Milman theorem, this face contains an
		extreme point of the feasible set.
		To see the support restriction, suppose $\mu$ assigns positive mass to three disjoint
		sets $E_j$. Choose coefficients $c_j$, not all zero, such that
		\[
			\sum_{j=1}^3 c_j\mu(E_j)=\sum_{j=1}^3 c_j\int_{E_j}r\,d\mu(r)=0.
		\]
		For small $\varepsilon>0$, the densities $1\pm\varepsilon\sum_j c_j\mathbf 1_{E_j}$
		relative to $\mu$ give distinct feasible laws averaging to $\mu$. Hence an extreme
		law has at most two support points. Replacing the marginals successively proves the
		reduction. A point mass must be at zero. It is the limit of equiprobable posteriors
		at $\pm\varepsilon$, so continuity of the minimized cost allows us to treat only
		nondegenerate binary laws.

		\emph{Choice of the reconstruction functions.}
		For nondegenerate binary laws of mean zero, the signs of $r$ and $s$ identify the
		four possible output pairs. At each pair we maximize
		\[
			G=A(rh_1+sh_2)+B(sh_1+rh_2)+(K+\tau rs)h_1h_2
		\]
		over $h_1,h_2\in\{-1,+1\}$. Suppose $r\ge s\ge0$. Among the choices with $h_1=h_2$,
		the pair $(+1,+1)$ maximizes $G$ since $A+B\ge0$. Among those with $h_1\ne h_2$,
		the pair $(+1,-1)$ maximizes $G$ since $A-B\ge0$. The difference in favor of agreement
		is $2(K+Br+As+\tau rs)\ge0$, where $K+Br\ge\min\{K,K+B\}\ge0$.
		By interchanging the terminals and reversing all signs, we may therefore take both
		reconstructions equal to the common sign whenever $rs>0$.

		When $rs<0$, matching the two posterior signs gives a gain of $2(A-B)(|r|+|s|)\ge0$
		over reversing them. Thus in each of the two remaining cells it suffices to consider
		the two common reconstructions and the coordinatewise reconstruction. This leaves
		nine patterns. Four agree in both cells, one disagrees in both, and four disagree in
		exactly one.

		\emph{Case 1 (agreement everywhere).}
		Here $G\le(A+B)|r+s|+K+\tau rs$. Since $\E[rs]=0$, the first entropy bound
		\eqref{limits:eq:commonentropy} and the common test give
		\begin{equation*}
			\J\ge F(\E|r+s|)-(A+B)\E|r+s|-K\ge -F^*(A+B)-K\ge -H-K.
		\end{equation*}

		\emph{Case 2 (coordinatewise reconstruction).}
		Here each output sign can be biased even though the corresponding posterior mean has
		expectation zero.
		Let $h_1=\sgn r$, $h_2=\sgn s$, $b_i=\E h_i$, $m_1=\E|r|$, and $m_2=\E|s|$.
		A binary law of mean zero and sign bias $b_i$ has positive and negative magnitudes
		$m_i/(1+b_i)$ and $m_i/(1-b_i)$, respectively. Hence $m_i\le1-|b_i|$ and its
		entropy cost is $\Phi_{b_i}(m_i)$. Independence makes the two terms with coefficient
		$B$ vanish, leaving
		\begin{equation*}
			\J=\Phi_{b_1}(m_1)+\Phi_{b_2}(m_2)-A(m_1+m_2)-Kb_1b_2-\tau m_1m_2.
		\end{equation*}
		Set $v_i=m_i/(1-b_i^2)\in[0,1]$. For $b=b_i$, $v=v_i$, the contribution of
		the monomial $x^{2n}$ to the average in \eqref{eq:Phi} is
		\[
			(1-b^2)v^{2n}\,\frac{(1-b)^{2n-1}+(1+b)^{2n-1}}{2}
			\ge(1-b^2)v^{2n}.
		\]
		All coefficients in \eqref{limits:eq:Fnu} are positive, so
		$\Phi_{b_i}(m_i)\ge(1-b_i^2)F(v_i)$. By the pair test and $H\ge F^*(A+B)\ge0$,
		\begin{align*}
			2\Phi_{b_i}(m_i)-2Am_i-Kb_i^2-\tau m_i^2
			&\ge (1-b_i^2)\bigl(2F(v_i)-2Av_i-\tau v_i^2\bigr)-Kb_i^2+\tau b_i^2(1-b_i^2)v_i^2\\
			&\ge -(1-b_i^2)(H+K)-Kb_i^2
			=-H-K+b_i^2 H\ge -H-K.
		\end{align*}
		Since $K,\tau\ge0$, the inequalities $2b_1b_2\le b_1^2+b_2^2$ and
		$2m_1m_2\le m_1^2+m_2^2$ bound $\J$ below by the average of these two left sides.
		This gives $\J\ge-H-K$.

		\emph{Case 3 (disagreement in one cell).}
		Simultaneously reversing all signs preserves $\J$ and allows us to place the
		disagreement at $(+,-)$. If both estimates equal $+1$ in the $(-,+)$ cell,
		interchange the terminals and reverse all signs. This leaves the disagreement cell
		unchanged and makes both estimates $-1$ in the $(-,+)$ cell.
		We may thus take $h_1=\sgn r$ in all four cells and $h_2=+1$ only in the $(+,+)$ cell.

		Let $\alpha=\Pr\{r>0\}$ and $\beta=\Pr\{s>0\}$. Write $r_0$ for the positive value
		of $r$ and $-h$ for the negative value of $s$. The other two values are
		$-\alpha r_0/(1-\alpha)$ and $(1-\beta)h/\beta$, respectively. Put
		$\delta=2\alpha(1-\beta)$ and $\theta=1-\delta$. Since $h_2=2\mathbf 1_{\{r>0,s>0\}}-1$,
		independence and the mean-zero conditions give
		\[
			\E[rh_1]=2\alpha r_0,\quad \E[sh_2]=\delta h,\quad
			\E[sh_1]=0,\quad \E[rh_2]=2\alpha\beta r_0.
		\]
		Also $h_1h_2=1-2\mathbf 1_{\{r>0,s<0\}}$, so
		\[
			\E G=A(2\alpha r_0+\delta h)+2B\alpha\beta r_0+K\theta+\tau\delta r_0h.
		\]

		If $\alpha\le1/2$, we compare this pattern with the two configurations used for necessity.
		Take $w=2\alpha\beta r_0/\theta$ and $v=(r_0+h)/2$.
		Lemma~\ref{limits:lem:domination} bounds the entropy cost below by
		$\theta F(w)+2\delta F(v)$. Since $\theta w=2\alpha\beta r_0$,
		$\theta w+2\delta v=2\alpha r_0+\delta h$, and $v^2\ge r_0h$, we obtain
		\begin{align*}
			\J&\ge\theta\{F(w)-(A+B)w-K\}
				+\delta\{2F(v)-2Av-\tau v^2\}\\
			&\ge-(\theta+\delta)(H+K)=-H-K,
		\end{align*}
		where the last step uses the common and pair tests, respectively.

		If $\alpha>1/2$, we instead use the bias bound \eqref{limits:eq:bias} to reduce the
		disagreement cell to the pair test. Set $b=2\alpha-1$ and
		$m=2\alpha r_0\le2(1-\alpha)=1-b$. Write $x=h$ and $y=(1-\beta)h/\beta$,
		so $\beta=x/(x+y)$ and $1-\beta=y/(x+y)$.
		With $T_0=\Phi_b(m)-(A+B)m+H$, substituting the preceding expression for $\E G$ gives
		\begin{equation*}
			(x+y)(\J+H+K)=x\bigl(F(y)+T_0\bigr)
			+y\Bigl(F(x)+T_0+Bm+K(1+b)-\bigl(A(1+b)+\tau m\bigr)x\Bigr).
		\end{equation*}
		By the bias inequality \eqref{limits:eq:bias} and the common test \eqref{limits:eq:common-test}, we have
		\begin{equation*}
			F(y)+T_0=\Phi_b(m)+F(y)-(A+B)m+H
			\ge F(m+by)-(A+B)m+H
			\ge (A+B)by.
		\end{equation*}
		Using $x(F(y)+T_0)\ge y(A+B)bx$ in the expansion of $(x+y)(\J+H+K)$ gives
		\begin{align*}
			(x+y)(\J+H+K)
			&\ge y\Bigl(\bigl[F(m)+F(x)-A(m+x)-\tau mx+H+K\bigr]\\
			&\qquad\quad +\bigl[\Phi_b(m)-F(m)\bigr]+b(K+Bx)\Bigr).
		\end{align*}
		The first bracket equals
		\begin{equation*}
			\frac12\bigl(H+K+2F(m)-2Am-\tau m^2\bigr)
			+\frac12\bigl(H+K+2F(x)-2Ax-\tau x^2\bigr)
			+\frac{\tau}{2}(m-x)^2\ge0
		\end{equation*}
		by \eqref{limits:eq:pair-test} and $\tau\ge0$. The second bracket is nonnegative
		by Jensen's inequality in \eqref{eq:Phi}. Finally $K+Bx\ge\min\{K,K+B\}\ge0$.
		This proves $\J\ge-H-K$ in the last case. The smallest admissible $H$ makes at
		least one test tight. The corresponding construction in the necessity argument
		attains the infimum in \eqref{eq:twoinf}.
	\end{proof}

	\emph{Application to the WA bound.}
	For fixed $(W,Q)$, Lemma~\ref{limits:thm:twotest} allows arbitrary reconstruction
	signs, including choices that depend on $W$. Its lower bound therefore applies to
	the decoder in Definition~\ref{def:WA}. The minimum in \eqref{eq:twoinf} with $F=F_t$
	is independent of $(W,Q)$. Averaging in \eqref{eq:master} gives, for every choice
	of parameters in $\mathcal C_t$,
	\begin{equation}\label{eq:certificate}
		\mathcal I_t\ge
		\lambda(1-d_X-d_Y)+\frac{M_A+M_D}{2}
		-\max\{K+F_t^*(A+B),L_t(A,\tau)\}.
	\end{equation}
	For each tuple in $\mathcal{RD}_{\rm WA}(S_t)$, Definition~\ref{def:WA} gives
	$\mathcal I_t\le R_1+R_2$ and $d_X+d_Y\le D_X+D_Y$ for some auxiliary tuple.
	Since $\lambda\ge0$, replacing $\mathcal I_t$ by $R_1+R_2$ and $d_X+d_Y$ by
	$D_X+D_Y$ preserves \eqref{eq:certificate}. For fixed $t$ and fixed parameters the
	resulting inequality defines a closed half-space containing $\mathcal{RD}_{\rm WA}(S_t)$.
	By \eqref{eq:WAintersection}, it also contains $\overline{\mathcal{RD}_{\rm WA}}$.
	Taking $D_X=D_Y=D$ in \eqref{eq:WAsection} and then taking the two suprema in
	\eqref{eq:lower} proves \eqref{eq:lowertheorem}.

	\emph{Evaluation of the scalar maxima.}
	Differentiating the series in \eqref{limits:eq:Fnu} with $T=S_t^2$ gives
	\[
		F_t'(x)=\sum_{n\ge1}\frac{1-kt^{n-1}}{2n-1}x^{2n-1}
		\ge a\at x,\qquad 0\le x<1.
	\]
	Thus $F_t'$ increases strictly from zero to infinity. Since $A+B\ge0$, the first
	equation in \eqref{eq:scalarroots} has a unique solution, which is zero precisely
	when $A+B=0$. This is the maximum point in $F_t^*(A+B)$.

	The derivative of the objective in \eqref{eq:Pt} is $2[A-j(v)]$, where
	$j(v)=F_t'(v)-\tau v$. By the same series, $j$ is strictly convex on $(0,1)$,
	$j(0)=0$, $j'(0)=a-\tau$, and $j(v)\to\infty$ as $v\uparrow1$.
	If $A>0$, then $j$ crosses the level $A$ exactly once, from below.
	If $A=0$, then $B=0$ by \eqref{eq:cone}. For $\tau\le a$, the maximum is at zero.
	For $\tau>a$, the function $j$ is initially negative and has exactly one positive
	zero, at which the objective attains its maximum. These cases give the rule in
	Theorem~\ref{thm:lower}.

	\emph{Dependence on the parameters and on distortion.}
	For each fixed $t$, the left-hand sides in \eqref{eq:norm} are nonnegative weighted
	sums of exponentials of affine functions. The remaining constraints are linear, so
	$\mathcal C_t$ is convex.
	The closed set $\mathcal C_t$ is also the closure of its part with $A>0$, since
	increasing $\lambda$ by any positive amount preserves feasibility and increases $A$.
	Both scalar maxima are suprema of affine functions of the parameters. The objective in
	\eqref{eq:lower} is therefore concave on $\mathcal C_t$. Finally, each parameter choice
	gives an affine function of $D$ of slope $-2\lambda$. Their supremum is convex
	and nonincreasing. The averaging in \eqref{eq:certificate} already allows arbitrary
	time sharing through $Q$. \hfill$\square$

	\begin{table}[!ht]\centering\small
		\caption{Remote sources and reference measures for the WA sum-rate constraint. The local channels remain arbitrary.}\label{tab:remotes}
		\begin{tabularx}{\textwidth}{@{}>{\raggedright\arraybackslash}p{.16\textwidth}YYY@{}}\toprule
			Case & Remote source & Reference measure & Scalar tests\\\midrule
			Two BSCs & $S_t$ with $t$ as in \eqref{eq:Btest} & Posterior in \eqref{eq:qB} with $\lambda=r_B'(z)$ & The pair test is tight at $z=\rho$. The common test follows from \eqref{eq:Btest}.\\[3pt]
			One encoder & $S_1$ & Reference in \eqref{eq:qE} with $w=v_e(k_E(u),u)$ & The common test is tight at $u=\rho/c_0$. The pair test follows from \eqref{eq:Epropagation}.\\[3pt]
			General bound & $S_t$, $k\le t\le1$ & Measures in \eqref{eq:reference} with parameters in $\mathcal C_t$ & Evaluate both maxima by \eqref{eq:scalarroots} and optimize \eqref{eq:lower}.\\\bottomrule
		\end{tabularx}
	\end{table}

	\subsection{Proof of Theorem~\ref{thm:matching}}\label{sec:matchingproof}
	We first prove sufficiency in \eqref{eq:matchset}. For each rate curve, we choose the
	slope $\lambda$ of its tangent and take the reference measure to be the posterior law
	of $S_t$ at each reconstruction pair of positive probability. This makes one of the
	two tests in Lemma~\ref{limits:thm:twotest} tight. The other test determines whether
	the resulting lower bound attains the sum rate of the construction.

	For necessity, a strict inequality at each feasible parameter vector would leave open
	the possibility of equality in the supremum. We bound the entire optimization for each
	$t$ by evaluating the WA sum-rate expression at a suitable auxiliary tuple. At a point
	on either curve we perturb the test channels while preserving both distortions. On a
	line segment of the convex envelope we let $W$ specify the operating point. A compactness
	argument then gives a strict gap uniform in $t$. We conclude by determining the ranges
	of the two conditions.

	\emph{A criterion for equality.}
	For parameters in $\mathcal C_t$, the two tests in
	Lemma~\ref{limits:thm:twotest} take the form
	\begin{equation}\label{eq:bothconditions}
		H\ge F_t^*(A+B),\qquad
		H+K+2F_t(v)-2Av-\tau v^2\ge0\quad(0\le v\le1).
	\end{equation}
	If both hold and at least one is tight, then
	$\max\{K+F_t^*(A+B),L_t(A,\tau)\}=H+K$.
	Since $K=(M_D-M_A)/2$, the corresponding objective in \eqref{eq:lower} is
	$\lambda\rho+M_A-H$. It suffices to make this value equal to the rate of the chosen construction.

	\subsubsection{Sufficiency of the BSC condition}
	Suppose $\mathsf B(k,z)$ holds at $z=\rho$ and choose $t$ as in \eqref{eq:Btest}.
	In the construction with two BSCs, $Q$ is constant and $(\hat X,\hat Y)=(U,V)$.
	Given $S_t=s$, the two outputs are independent signs of mean $sz$. Consequently,
	\[
		P_{\hat X\hat Y|S_t}(h_1,h_2|s)=\frac{(1+szh_1)(1+szh_2)}4,\qquad
		P_{\hat X\hat Y}(h_1,h_2)=\frac{1+kz^2h_1h_2}{4}.
	\]
	Each output pair has positive probability. To attain equality in \eqref{eq:variational},
	set $q=P_{S_t|\hat X,\hat Y}$. For $h=\pm1$, Bayes' rule gives
	\begin{equation}\label{eq:qB}
		q(s|h,h)=\pi_s\frac{(1+szh)^2}{1+kz^2},\qquad
		q(s|h,-h)=\pi_s\frac{1-s^2z^2}{1-kz^2}.
	\end{equation}
	Both measures have mass one, so \eqref{eq:norm} holds with equality.
	Matching the log densities in \eqref{eq:reference} on the support of $\pi$ gives
	\[
		a_0=-\ln(1+kz^2),\quad b_0=-\ln(1-kz^2),\quad
		a_1=\frac{2}{\sqrt t}\at(\sqrt t\,z),\quad a_2=b_2=\frac1t\ln(1-tz^2).
	\]
	At $t=k$ the value at $s=0$ is immaterial because $\pi_0=0$.

	Substituting these coefficients and $\lambda=r_B'(z)$ into \eqref{eq:coeff} gives
	\begin{equation}\label{eq:Bcoeff}
		A=\frac{\lambda}{2}-\frac{k}{\sqrt t}\at(\sqrt t\,z),\quad
		B=\frac{k\lambda}{2}-\frac{k}{\sqrt t}\at(\sqrt t\,z),\quad
		K=\at(kz^2),\quad \tau=kK.
	\end{equation}
	Since $kz^2<z$ and $kz<1$, we have $\lambda>0$. Thus $A-B=a\lambda/2>0$.
	Together with $A+B=c_t\ge0$, this gives $A>0$ and $A\ge|B|$.
	Convexity of $\at$ on $[0,1)$ gives $\at(\sqrt t\,z)\le\sqrt t\,\at z$, whence
	$B\ge-k^2zK$ and $K+B\ge(1-k^2z)K>0$. Since $0<\tau\le K$, all the constraints
	in \eqref{eq:cone} hold.

	To evaluate the pair test, use $F_t'(z)=\at z-(k/\sqrt t)\at(\sqrt t\,z)$ and
	$\lambda/2=\at z-kzK$ to obtain $F_t'(z)=A+\tau z$.
	Since $A>0$, Theorem~\ref{thm:lower} makes $z$ the unique maximizer in \eqref{eq:Pt}.
	Hence the pair test is tight for
	\[
		H=2Az+\tau z^2-2F_t(z)-K
		=2\{zF_t'(z)-F_t(z)\}-(1+kz^2)K=H_t.
	\]
	The common test now follows from $A+B=c_t$ and \eqref{eq:Btest}.

	To evaluate the resulting objective, use \eqref{eq:gidentities} to write
	\[
		2\{zF_t'(z)-F_t(z)\}=-\ln(1-z^2)+\frac kt\ln(1-tz^2).
	\]
	The second term cancels the corresponding term in $M_A=-\ln(1+kz^2)+(k/t)\ln(1-tz^2)$.
	Using $g(x)=\ln(1+x)-(1-x)\at x$ at $x=kz^2$ gives
	\[
		\lambda z+M_A-H_t
		=2g(z)+(1-kz^2)K-\ln(1+kz^2)
		=2g(z)-g(kz^2)=r_B(z).
	\]
	Since the BSC construction is available in \eqref{eq:uppermixture}, the two bounds satisfy
	\[
		B_p(D)\le\lb(D)\le R(D)\le\ub(D)\le B_p(D).
	\]
	This also proves that the BSC point lies on the lower convex envelope.

	\subsubsection{Sufficiency of the one-encoder condition}
	Suppose $\rho=c_0u$ with $0<u<1$ and $\Delta_E(k,u)\ge0$. We take $t=1$, for
	which $F_1=ag$. Since the two reconstructions always agree, equality in
	\eqref{eq:variational} determines the reference distribution only on pairs $(h,h)$.
	We must choose the reference distribution on $(h,-h)$ so that the pair test holds for
	all $v$ and $\tau$ is nonnegative.

	\emph{Choice of reference distribution.}
	Given $S_1=s$ and either choice of active encoder, the common BSC output equals $h$
	with probability $(1+suh)/2$. Hence its posterior law for $S_1$ is independent of
	the choice of encoder. For unequal outputs, we use the posterior from
	\eqref{eq:qB} with BSC correlation $w$. This gives
	\begin{equation}\label{eq:qE}
		q(s|h,h)=\pi_s(1+suh),\qquad
		q(s|h,-h)=\pi_s\frac{1-s^2w^2}{1-kw^2},\qquad 0\le w<1.
	\end{equation}
	Both distributions are normalized. Matching their log densities in \eqref{eq:reference} gives
	\[
		a_0=0,\quad a_1=\at u,\quad a_2=\tfrac12\ln(1-u^2),\quad
		b_0=-\ln(1-kw^2),\quad b_2=\ln(1-w^2).
	\]
	The slope with respect to reliability $c_0u$ is $\lambda=g'(u)/c_0=2\at u/(1+k)$.
	Substitution in \eqref{eq:coeff} gives
	\begin{equation}\label{eq:Ecoeff}
		\begin{aligned}
			A&=\frac{a(k+2)}{2(1+k)}\at u,\qquad
			B=\frac{ak}{2(1+k)}\at u,\\
			\tau&=\frac{k}{2}\ln\frac{1-w^2}{\sqrt{1-u^2}(1-kw^2)},\qquad
			K-\tau=-\frac a2\ln(1-kw^2).
		\end{aligned}
	\end{equation}
	Since $A+B=a\at u=F_1'(u)$, the maximum in $F_1^*(A+B)$ occurs at $u$. By \eqref{eq:gidentities}, the
	first inequality of \eqref{eq:bothconditions} is tight for $H=-\tfrac a2\ln(1-u^2)$. We need a single $w$
	that makes the second inequality hold for all $v$ and satisfies $\tau\ge0$.

	\emph{The pair test.}
	For a fixed $w$, write the left-hand side of the second inequality in
	\eqref{eq:bothconditions} as
	\[
		J_w(v)=H+K+2ag(v)-2Av-\tau v^2.
	\]
	Only $K-\tau v^2$ depends on $w$. For BSCs of correlation $v<1$,
	each unequal pair has probability $(1-kv^2)/4$. Its posterior in \eqref{eq:qB}
	is $q_v^-=(\pi_s(1-s^2v^2)/(1-kv^2))_{s\in\{0,\pm1\}}$.
	Thus replacing $q_v^-$ by $q_w^-$ changes the log-ratio expectation only on these two pairs.
	Equivalently, subtraction in \eqref{eq:Ecoeff} gives
	\begin{align*}
		J_v(v)-J_w(v)
		&=\frac{k(1-v^2)}{2}\ln\frac{1-v^2}{1-w^2}
			-\frac{1-kv^2}{2}\ln\frac{1-kv^2}{1-kw^2}\\
		&=\frac{1-kv^2}{2}\KL(q_v^-\Vert q_w^-)\ge0.
	\end{align*}
	Substituting $w=v$ in \eqref{eq:Ecoeff} yields $J_v(v)=\mathcal P(k,u,v)$.
	Hence $J_w(v)\le\mathcal P(k,u,v)$ for every fixed $w<1$, including at $v=1$ by continuity.

	We show that one choice of $w$ attains this upper bound at the minimizer of
	$\mathcal P(k,u,\cdot)$. Put $x=v^2$. The function $x\mapsto\mathcal P(k,u,\sqrt x)$
	is strictly convex. Indeed, $g(\sqrt x)$ is convex by \eqref{eq:g}, the coefficient
	of $\sqrt x$ is negative, and
	\[
		\frac{d^2}{dx^2}\frac{k\ell(x)-\ell(kx)}2
		=\frac{k(1-k)}{2(1-x)(1-kx)}>0.
	\]
	The derivative of $x\mapsto\mathcal P(k,u,\sqrt x)$ tends to $-\infty$ at zero and
	to $+\infty$ at one. Its unique minimizer is therefore $x_e=v_e(k,u)^2\in(0,1)$.
	For later use, differentiating \eqref{eq:PE} with respect to $v$ gives
	\begin{equation}\label{eq:Ederivv}
		\frac12\frac{\partial\mathcal P}{\partial v}
		=a\at v-\frac{a(k+2)}{2(1+k)}\at u
		-\frac{kv}{4}\ln\frac{(1-v^2)^2}{(1-u^2)(1-kv^2)^2}.
	\end{equation}

	Take $w=v_e(k,u)$. The function $x\mapsto J_w(\sqrt x)$ is strictly convex since
	$K-\tau x$ is affine and $A>0$. The difference
	$\mathcal P(k,u,\sqrt x)-J_w(\sqrt x)$ is nonnegative and vanishes at $x_e$.
	Its derivative vanishes there as well. Thus $J_w(\sqrt x)$ is stationary at $x_e$ and
	\[
		\min_{0\le v\le1}J_{v_e(k,u)}(v)=J_{v_e(k,u)}(v_e(k,u))=\Delta_E(k,u).
	\]

	\emph{Existence of the threshold.}
	The choice $w=v_e(k,u)$ maximizes the minimum of $J_w$ before imposing $\tau\ge0$.
	To satisfy this constraint, we identify the least $k$ for which $\Delta_E(k,u)\ge0$
	and use the minimizer at that value of $k$.

	Fix $u$ and divide $\mathcal P(k,u,v)$ by $a=1-k$.
	The coefficient of $-\ln(1-u^2)$ is $1/2+k(1-v^2)/(4a)$, strictly increasing in
	$k$ when $v<1$. The term $-(k+2)v\at u/(1+k)$ is strictly increasing in $k$ for
	$v>0$. For $x=v^2>0$, convexity of $\ell$ implies that the secant slope between
	$kx$ and $x$ is nondecreasing in $k$. Consequently,
	\begin{equation}\label{eq:Esecant}
		\frac{k\ell(x)-\ell(kx)}{1-k}
		=\frac{\ell(x)-\ell(kx)}{1-k}-\ell(x)
	\end{equation}
	is nondecreasing in $k$, including at $x=0$ where it vanishes.
	Thus $\mathcal P(k,u,v)/a$ increases strictly in $k$ for every $v\in[0,1]$.
	For $k_1<k_2$, evaluating both normalized objectives at a minimizer for $k_2$
	proves strict increase of $\Delta_E(k,u)/a$. This minimum is continuous for
	$0\le k<1$ by joint continuity and compactness of $[0,1]$ in $v$.

	At $k=0$, differentiation gives the minimizer $v=u$ and the minimum $\tfrac12\ln(1-u^2)<0$. To see that
	$\Delta_E(k,u)/a\to+\infty$ as $k\uparrow1$, take a convergent subsequence of minimizers. If its limit is
	below one, the term $-k(1-v^2)\ln(1-u^2)/(4a)$ diverges. If the limit is one, the
	right side of \eqref{eq:Esecant} is nondecreasing in $x$, since its derivative is
	$k\{\ell'(x)-\ell'(kx)\}/(1-k)\ge0$. For fixed $x<1$ its limit as $k\uparrow1$ is
	$x\ell'(x)-\ell(x)=-x-\ln(1-x)$. Along the subsequence, $v^2$ eventually exceeds each
	such $x$. Letting $x\uparrow1$ proves divergence in this case too. The remaining negative
	term is bounded for fixed $u$. Thus the normalized minimum increases continuously from a
	negative value to infinity and has a unique zero $k_E(u)$.

	\emph{Feasibility for $k\ge k_E(u)$.}
	Let $k_0=k_E(u)$ and fix $w=v_e(k_0,u)$. Evaluate all coefficients at $k_0$ first.
	Since $J_w$ has an interior minimum of zero at $w$, we have $J_w(w)=J_w'(w)=0$.
	The derivative condition gives $a\at w=A+\tau w$.
	Eliminating $A$ from the value equation and using \eqref{eq:gidentities} gives
	\[
		0=-\tfrac a2\ln(1-u^2)+K+a\ln(1-w^2)+\tau w^2.
	\]
	Using \eqref{eq:Ecoeff} and collecting logarithms yields
	\begin{equation}\label{eq:Ecritical}
		\ln\frac{1-w^2}{\sqrt{1-u^2}(1-k_0w^2)}
		=-\frac{1-k_0}{2-k_0+k_0w^2}\ln(1-k_0w^2)>0.
	\end{equation}
	The logarithm on the left of \eqref{eq:Ecritical} is positive at $k_0$ and increases when $k_0$ is
	replaced by any larger $k<1$ with $u,w$ fixed. Since $k/(1-k)$ also increases, \eqref{eq:Ecoeff} implies
	that $\tau/a$ is positive and increasing. Since $K-\tau>0$ and $A>B>0$, all constraints in
	\eqref{eq:cone} hold for $k\ge k_0$.

	It remains to verify the pair test with $w$ fixed at $v_e(k_0,u)$ as $k$ increases.
	Writing $K-\tau v^2=(K-\tau)+\tau(1-v^2)$ gives
	\begin{equation}\label{eq:Epropagation}
		\frac{J_w(v)}{a}=-\frac12\ln(1-u^2)+2g(v)-\frac{k+2}{1+k}v\at u
		-\frac12\ln(1-kw^2)+\frac{\tau}{a}(1-v^2).
	\end{equation}
	Every term is nondecreasing in $k$ for fixed $u,v,w$. At $k_0$ the minimum is zero, so
	\eqref{eq:Epropagation} is nonnegative for all $k\ge k_0$. The first inequality remains tight. Since
	\eqref{eq:qE} gives $M_A=\tfrac k2\ln(1-u^2)$, the objective equals
	\[
		\lambda c_0u+M_A-H=u\at u+\tfrac12\ln(1-u^2)=g(u).
	\]
	It follows that $E_p(D)\le\lb(D)\le R(D)\le\ub(D)\le E_p(D)$, as desired.

	\subsubsection{A sufficient condition for strict inequality}\label{sec:hidden}
	Write $U_\rho=\ub(D)$ and let $\mathcal L_t(\xi)$ denote the objective in
	\eqref{eq:lower} at $\xi\in\mathcal C_t$. For any tuple in Definition~\ref{def:WA}
	with $S=S_t$ and $d_X,d_Y\le D$, \eqref{eq:certificate} gives
	\[
		\sup_{\xi\in\mathcal C_t}\mathcal L_t(\xi)\le\mathcal I_t.
	\]
	We prove \eqref{eq:strict} by finding, for each $t$, a finite auxiliary tuple with
	$\mathcal I_t<U_\rho$. By \eqref{eq:certificate}, each such auxiliary tuple provides an upper
	bound on the supremum of $\mathcal L_t(\xi)$ over
	$\xi\in\mathcal C_t$. For this purpose, it suffices
	that the tuple satisfy the factorization in \eqref{eq:WAlaw} and
	the two distortion constraints. The individual rate
	constraints in \eqref{eq:WAregion} are not required.

	\emph{Uniformity in the remote source.}
	Fix $t$ and an auxiliary tuple with gap $\gamma_t=U_\rho-\mathcal I_t>0$.
	Keep the distribution $P_{WQ}$, the two local channels, and the decoder fixed as the
	parameter in \eqref{eq:remote} varies over $[k,1]$. The marginal $P_{XY}$ is unchanged,
	so both distortions remain fixed. Label the states of the remote source by $0,+,-$.
	The joint probabilities are continuous in the parameter, including at $k$, where the
	state $0$ has probability zero. By continuity of finite-alphabet entropy, the same
	tuple gives a gap of at least $\gamma_t/2$ on a relative neighborhood of $t$.
	If such a tuple exists for every $t$, compactness of $[k,1]$ gives a finite subcover
	with centers $t_1,\ldots,t_m$. Hence
	\[
		\lb(D)\le U_\rho-\tfrac12\min_{1\le j\le m}\gamma_{t_j}<U_\rho.
	\]

	\emph{A common decoder for different test channels.}
	We construct WA auxiliaries for which $(U,V)$ conveys exactly the same information
	about $S_t$ as $(\hat X,\hat Y)$ given $Q$. This allows us to vary the test channels
	without changing the decoder. In this construction we use bits and denote addition
	modulo two by $\oplus$.

	Let $M$ specify a row of Table~\ref{tab:hidden} and choose $(M,Q)$ independently
	of $(S_t,X,Y)$. Set $W=(M,C_1,C_2)$, where $C_1,C_2$ are independent fair bits
	independent of $(M,Q,S_t,X,Y)$. Given $(M,Q)$, let
	$Z_X=X\oplus N_X$ and $Z_Y=Y\oplus N_Y$,
	where $N_X$ and $N_Y$ are conditionally independent
	Bernoulli random variables, jointly independent of
	$(S_t,X,Y,C_1,C_2)$ given $(M,Q)$.
	Their crossover probabilities may depend on $(M,Q)$. In all rows let
	$U=(U_1,U_2)$ and $V=(V_1,V_2)$ and use the decoder
	\begin{equation}\label{eq:maskeddecoder}
		\hat X=U_1\oplus V_2,\qquad \hat Y=U_2\oplus V_1.
	\end{equation}
	\begin{table}[!ht]
		\centering\small
		\caption{Auxiliary variables and reconstructions for the decoder in \eqref{eq:maskeddecoder}.}
		\label{tab:hidden}
		\begin{tabular*}{\linewidth}{@{\extracolsep{\fill}}lccc@{}}
			\toprule
			Choice of $M$ & $U$ & $V$ & $(\hat X,\hat Y)$\\ \midrule
			Two BSCs & $(Z_X\oplus C_2,C_1)$ & $(Z_Y\oplus C_1,C_2)$ & $(Z_X,Z_Y)$\\
			$X$ only & $(Z_X\oplus C_2,Z_X\oplus C_1)$ & $(C_1,C_2)$ & $(Z_X,Z_X)$\\
			$Y$ only & $(C_1,C_2)$ & $(Z_Y\oplus C_2,Z_Y\oplus C_1)$ & $(Z_Y,Z_Y)$\\
			Swap and complement & $(C_1,Z_X\oplus C_2\oplus1)$ & $(C_2,Z_Y\oplus C_1\oplus1)$
			& $(1\oplus Z_Y,1\oplus Z_X)$\\ \bottomrule
		\end{tabular*}
	\end{table}

	For fixed $(W,Q)$, each auxiliary depends only on the local observation and the
	corresponding private noise, as required by \eqref{eq:WAlaw}. Fix an output $(h_1,h_2)$
	of \eqref{eq:maskeddecoder}. It has four preimages, one for each choice of $(U_1,U_2)$,
	since $V_2=h_1\oplus U_1$ and $V_1=h_2\oplus U_2$. For fixed $(M,Q,Z_X,Z_Y)$, the map
	from $(C_1,C_2)$ to $(U_1,U_2)$ is a bijection in every row. Thus, conditional on
	$(\hat X,\hat Y,Q,S_t,M)$, the pair $(U,V)$ is uniform on the four preimages of
	$(\hat X,\hat Y)$. The chain rule gives
	\begin{equation}\label{eq:maskedinfo}
		I(S_t;U,V\mid Q)=I(S_t;\hat X,\hat Y\mid Q).
	\end{equation}
	Furthermore, for each fixed realization of
	$(M,Q,Z_X,Z_Y)$, the mappings from $(C_1,C_2)$
	to $U$ and to $V$ are both bijective.
	Since $(C_1,C_2)$ is uniform and independent of
	$(S_t,M,Q,Z_X,Z_Y)$, we have
	\[
	I(S_t;U\mid Q)=I(S_t;V\mid Q)=0.
	\]
	Consequently, the chain rule gives
	\[
	\begin{aligned}
		I(S_t;U\mid V,Q)
		&=I(S_t;U,V\mid Q)\\
		&=I(S_t;V\mid U,Q).
	\end{aligned}
	\]
	Adding the two individual rate constraints in \eqref{eq:WAregion}
	for this auxiliary tuple would therefore yield
	\[
	R_1+R_2\ge
	\mathcal I_t+I(S_t;U,V\mid Q).
	\]
	Thus, $\mathcal I_t<U_\rho$ alone does not imply
	that the same tuple satisfies all the rate constraints
	in \eqref{eq:WAregion} at a sum rate below $U_\rho$.

	Both local terms already condition on $W$. In each row, given $W,Q$, every active BSC
	output and its local auxiliary determine one another, and an inactive auxiliary is constant.
	Thus the local terms average the corresponding BSC mutual informations over the rows.

	For comparison, fix a row and a value of $Q$ and suppress this conditioning.
	Let $Z$ collect the active BSC outputs. Since $S_t\leftrightarrow(X,Y)\leftrightarrow Z$ and the two
	local observations and their respective outputs are conditionally independent
	across terminals given $S_t$,
	\[
		I(S_t;Z)+I(X;Z_X\mid S_t)+I(Y;Z_Y\mid S_t)
		=I(S_t;Z)+I(X,Y;Z\mid S_t)=I(X,Y;Z),
	\]
	where we omit terms for inactive encoders. In each row, $Z$ and $(\hat X,\hat Y)$
	determine one another. Hence, for a fixed row, \eqref{eq:maskedinfo} recovers the
	BT sum rate. The identity also holds after averaging over $Q$ when $Q$ specifies
	the row.

	\emph{First-order variation at fixed distortion.}
	Return to signs. Let $\mathcal S_t=\{\sigma:\pi_\sigma>0\}$.
	For each reconstruction pair $(h_1,h_2)$, let
	$q(\cdot\mid h_1,h_2)$ be a strictly positive
	probability mass function on $\mathcal S_t$,
	extended by zero outside $\mathcal S_t$. Using \eqref{eq:maskedinfo}, we can write the
	difference between the two sides of \eqref{eq:variational} as an average relative
	entropy. Specifically,
	\begin{equation}\label{eq:KLremainder}
		\begin{aligned}
			I(S_t;U,V\mid Q)
			&=\E\ln\frac{q(S_t|\hat X,\hat Y)}{\pi_{S_t}}\\
			&\quad+\E\KL\bigl(P_{S_t|\hat X,\hat Y,Q}\,\Vert\,q(\cdot|\hat X,\hat Y)\bigr).
		\end{aligned}
	\end{equation}
	At each reconstruction pair of positive probability before the perturbation, take
	$q$ to be the posterior distribution of $S_t$ given this pair and $Q$. For the two
	constructions considered below, this distribution depends only on the pair.
	For fixed $t$, a smooth perturbation of size $\varepsilon$ changes each such posterior
	probability by $O(\varepsilon)$, since the denominator in Bayes' rule stays bounded
	away from zero. For any probability mass function $P$ supported on
	$\mathcal S_t$, the inequality $\ln x\le x-1$ gives
	\[
	\begin{aligned}
		D_{\mathrm{KL}}(P\|q)
		&\le \sum_{\sigma\in\mathcal S_t}
		P(\sigma)\left(\frac{P(\sigma)}{q(\sigma)}-1\right)\\
		&=\sum_{\sigma\in\mathcal S_t}
		\frac{(P(\sigma)-q(\sigma))^2}{q(\sigma)}.
	\end{aligned}
	\]
	For fixed $t$, the reference probabilities are strictly
	positive on the finite set $\mathcal S_t$.
	Since each posterior probability changes by
	$O(\varepsilon)$, the triples $(\hat X,\hat Y,Q)$
	of initially positive probability contribute
	$O(\varepsilon^2)$ to the remainder in \eqref{eq:KLremainder}.
	For new outputs we
	will choose $q$ so that their contribution vanishes.

	Let $\mathcal I_t^q$ denote $\mathcal I_t$ with the remote term replaced by the
	first term on the right of \eqref{eq:KLremainder}. For fixed $q$, this expression
	is linear in the row probabilities. Write $f(x)$ for its value on the original
	construction at common reliability $x$, keeping $q$ fixed at the posterior for
	$x=\rho$. Assign total probability $\varepsilon$ to new rows whose average
	reliability is $y$ for each source. To keep both distortions fixed, change the
	reliability of the original construction to
	\[
		x_\varepsilon=\frac{\rho-\varepsilon y}{1-\varepsilon}
		=\rho+\varepsilon(\rho-y)+O(\varepsilon^2).
	\]
	Varying $x$ near $\rho$ along the original curve does not change the support of
	the reconstruction pair. The fixed-row calculation and \eqref{eq:KLremainder}
	therefore show that $f(x)$ differs from the rate on this curve by $O((x-\rho)^2)$.
	In particular, $f(\rho)$ is the original rate and $f'(\rho)=\lambda$ is the
	slope of the curve. Both curves are smooth at the interior points considered here.
	In the expansion of $(1-\varepsilon)f(x_\varepsilon)+\varepsilon\mathcal I_{t,\mathrm{new}}^q$,
	the coefficient of $\varepsilon$ is
	\begin{equation}\label{eq:firstvariation}
		\bigl(\mathcal I_{t,\mathrm{new}}^q-\lambda y\bigr)
		-\bigl(\mathcal I_{t,\mathrm{orig}}^q-\lambda\rho\bigr).
	\end{equation}
	Here $\mathcal I_{t,\mathrm{orig}}^q=f(\rho)$. The same coefficient applies to
	$\mathcal I_t$ when the contribution from new outputs to \eqref{eq:KLremainder} is
	$O(\varepsilon^2)$. For a reference of the form \eqref{eq:reference},
	\eqref{eq:master} holds with equality for $\mathcal I_t^q$. In particular,
	$\mathcal I_t^q-\lambda y=(M_A+M_D)/2+\E_{W,Q}\J$ for the added rows, since
	$d_X+d_Y=1-y$. Subtracting the corresponding identity at $\rho$ reduces
	\eqref{eq:firstvariation} to the difference of two averages of $\J$.
	This identity does not require \eqref{eq:cone}.

	\subsubsection{Necessity on the BSC curve}
	Suppose the BSC point attains $U_\rho=r_B(z)$ at $z=\rho$, but $\mathsf B(k,z)$
	fails. Fix $t\in[k,1]$, take $Q$ constant, and use \eqref{eq:qB} with
	$\lambda=r_B'(z)$. The sign of $c_t$ determines which perturbation to use.
	All four reconstruction pairs have positive probability. Since
	$q(s|h_1,h_2)/\pi_s\ge(1-z)^2/(1+kz^2)$ on the support of $\pi$, the remainder in \eqref{eq:KLremainder}
	is $O(\varepsilon^2)$. By \eqref{eq:Bcoeff} the original value of $\J$ is $2F_t(z)-2Az-\tau z^2=-H_t-K$.

	\emph{Case $c_t\ge0$.}
	Since $\mathsf B(k,z)$ fails, we have $H_t<F_t^*(c_t)$. Choose $w$ maximizing
	$c_tw-F_t(w)$ over $[0,1]$. Give each one-encoder row in Table~\ref{tab:hidden}
	probability $\varepsilon/2$ and correlation $w$. These rows have average reliability
	$c_0w$ for each source. Use the first row with correlation
	$(z-\varepsilon c_0w)/(1-\varepsilon)$ the rest of the time. Each one-encoder row
	gives $\J=F_t(w)-c_tw-K$. By \eqref{eq:firstvariation},
	\[
		\mathcal I_t(\varepsilon)
		=r_B(z)+\varepsilon\{H_t-F_t^*(c_t)\}+O(\varepsilon^2)<r_B(z)
	\]
	for sufficiently small $\varepsilon>0$.

	\emph{Case $c_t<0$.}
	Here reversing the common estimate decreases the functional.
	For equal signs $Z_X=Z_Y=h$, the term in \eqref{limits:eq:functional} linear in the
	common decoder sign is $-c_t(r+s)h$. In signs, the last row of
	Table~\ref{tab:hidden} outputs $(-Z_Y,-Z_X)$, so it reverses the equal signs and preserves unequal signs.
	Use it with probability $\varepsilon$ and channel correlation $z$. Since $\E[X(-Z_Y)]=\E[Y(-Z_X)]=-kz$,
	the first row must use correlation $(z+\varepsilon kz)/(1-\varepsilon)$. Under the product of the two
	output marginals given $(W,Q)$, the two equal-sign pairs have total probability $1/2$. On each, $r=s=zh$
	and reversing both estimates changes the integrand of $\J$ by $4zc_t$. Thus \eqref{eq:firstvariation}
	gives
	\[
		\mathcal I_t(\varepsilon)=r_B(z)+2\varepsilon zc_t+
		O(\varepsilon^2)<r_B(z).
	\]
	In both cases the adjusted correlation lies in $(0,1)$ for all sufficiently small
	$\varepsilon>0$ since $0<z<1$. The finite-cover argument in Section~\ref{sec:hidden}
	now proves \eqref{eq:strict}.

	\subsubsection{Necessity on the one-encoder curve}
	Suppose $U_\rho=g(u)$, $\rho=c_0u$, $0<u<1$, and $\Delta_E(k,u)<0$.
	We perturb the one-encoder construction by using two BSCs with probability
	$\varepsilon$. We first compute the variation for an arbitrary correlation $v\in(0,1)$.
	We then show that the choice $v=v_e(k,u)$ decreases $\mathcal I_t$ to first order
	for every $t\in[k,1]$.

	Let $Q$ select either encoder with equal probability. Given $Q$, use the first row of
	Table~\ref{tab:hidden} with probability $\varepsilon$ and channel correlation $v$. Otherwise use the
	one-encoder row specified by $Q$ with channel correlation $(u-\varepsilon v/c_0)/(1-\varepsilon)$. This
	is in $(0,1)$ for small $\varepsilon$ and makes both average reconstruction correlations equal to $c_0u$.

	The original one-encoder construction assigns zero probability to unequal estimates.
	For these new outputs we must specify the reference distribution separately. Extend
	\eqref{eq:qE} to $S_t$ by setting
	\[
		q(s\mid h,h)=\pi_s(1+suh),\qquad
		q(s\mid h,-h)=\pi_s\frac{1-s^2v^2}{1-kv^2},
		\qquad s\in\{0,\pm\sqrt t\}.
	\]
	Both distributions have mass one since $\E S_t=0$ and $\E S_t^2=k$. For equal
	outputs, $q(s\mid h,h)/\pi_s\ge1-u>0$ on the support of $\pi$, so their contribution
	to the remainder in \eqref{eq:KLremainder} is $O(\varepsilon^2)$. Only the two BSCs
	can produce unequal outputs. By \eqref{eq:qB}, their posterior given $(h,-h)$ and
	either value of $Q$ is exactly $q(\cdot\mid h,-h)$ for every $\varepsilon>0$.
	Their contribution to the remainder is therefore zero.

	Put $T=S_t^2$. We evaluate the three contributions to $\mathcal I_{t,\mathrm{new}}^q$.
	By \eqref{eq:localinfo}, the local terms sum to $2g(v)-2\E g(\sqrt T\,v)$.
	Given $S_t=s$ and the first row, the probability of $(h,h)$ is $(1+svh)^2/4$.
	Using $\ln(1+suh)=\tfrac12\ln(1-s^2u^2)+h\at(su)$ and summing over $h=\pm1$
	gives the contribution from equal estimates,
	\[
		\E\left[\frac{1+Tv^2}{4}\ln(1-Tu^2)
		+v\sqrt T\at(\sqrt T\,u)\right].
	\]
	For each unequal pair the conditional probability given $S_t=s$ and the first row is $(1-s^2v^2)/4$. The
	log ratio is $\ln[(1-s^2v^2)/(1-kv^2)]$. Summing over the two pairs and averaging over $S_t$ gives
	$\{\E\ell(Tv^2)-\ell(kv^2)\}/2$. Finally, the original rate is $g(u)$ and
	$\lambda\rho-g(u)=-\tfrac12\ln(1-u^2)$. Inserting these terms and $\lambda v=2v\at u/(1+k)$ in
	\eqref{eq:firstvariation} yields
	\begin{equation}\label{eq:GammaE}
		\begin{aligned}
			\mathcal I_t(\varepsilon)&=g(u)+\varepsilon\Gamma_t(v)+O(\varepsilon^2),\\
			\Gamma_t(v)&=-\frac12\ln(1-u^2)+2g(v)-\frac{2v\at u}{1+k}
			-\frac12 \ell(kv^2)+\E\psi(T),\\
			\psi(x)&=\frac{1+xv^2}{4}\ln(1-xu^2)-2g(\sqrt x\,v)
			+v\sqrt x\at(\sqrt x\,u)+\frac12 \ell(xv^2).
		\end{aligned}
	\end{equation}
	For $t=1$, we have $\E\psi(T)=k\psi(1)$ since $T\in\{0,1\}$ and $\psi(0)=0$.
	The coefficients of $v\at u$ and $\ln(1-u^2)$ in $\Gamma_1(v)$ are then
	$k-2/(1+k)=-a(k+2)/(1+k)$ and $-(2-k-kv^2)/4$, respectively.
	Consequently, $\Gamma_1(v)=\mathcal P(k,u,v)$.

	For general $t$, the only term that changes is $\E\psi(T)$. Since $\E T=k$,
	the comparison $\Gamma_t(v_e)\le\Gamma_1(v_e)$ follows if the graph of $\psi$
	lies below the chord joining its endpoints at $v=v_e$. The following lemma
	establishes this inequality.

	\begin{lemma}\label{lem:chord}
		Let $0<k,u<1$ and $v_0=\sqrt{1-\sqrt{1-u^2}}$. The minimizer $v_e$ in
		\eqref{eq:PE} satisfies $v_e>v_0$. For $v_0\le v<1$, the function in \eqref{eq:GammaE} satisfies
		\begin{equation}\label{eq:chord}
			\psi(x)\le x\psi(1),\qquad 0\le x\le1.
		\end{equation}
	\end{lemma}

	The proof is given in Appendix~\ref{app:chord}.

	Taking $v=v_e(k,u)$ in \eqref{eq:chord} and averaging over $T$ gives
	$\E\psi(T)\le k\psi(1)$. Thus \eqref{eq:GammaE} yields
	\[
		\Gamma_t(v_e)\le\Gamma_1(v_e)=\Delta_E(k,u)<0.
	\]
	For each $t$, a sufficiently small positive $\varepsilon$ therefore gives
	$\mathcal I_t(\varepsilon)<g(u)$. The compactness argument in Section~\ref{sec:hidden}
	proves \eqref{eq:strict}.

	\subsubsection{Strict inequality on a line segment of the convex envelope}
	Suppose that a nontrivial mixture of two distinct points $(x_1,y_1)$ and $(x_2,y_2)$
	attains $U_\rho$, with weights $\theta$ and $1-\theta$ for some $0<\theta<1$.
	By Section~\ref{sec:upperproof}, both points lie on the same supporting line at
	$\rho$. We will show that assigning the choice of point to $W$ strictly decreases
	the remote information term.

	We first verify that every point of contact is interior to its rate curve.
	Since $kz^2\le z$ and $c_0u\le u$, we have $r_B(z)\ge g(z)$ and $g(u)\ge g(c_0u)$.
	Jensen's inequality gives $U_\rho\ge g(\rho)>0$. The envelope
	vanishes at zero, so any supporting slope $\lambda$ satisfies
	$\lambda\ge U_\rho/\rho>0$ and is finite at the interior point $\rho$.
	By \eqref{eq:upperdual}, $C_E(\lambda)=\ln\cosh(c_0\lambda)>0$ excludes a contact at zero.
	At $z=1$ and $u=1$ the left derivatives of the respective rate curves diverge to infinity.
	A line of finite slope through either endpoint would therefore lie above the curve immediately
	to its left. This argument also excludes $u=1$ when a single point attains the upper bound.

	Let $J\in\{1,2\}$ select the operating point according to the prescribed weights,
	independently of the source, and take $Q$ constant. Given $J$, let $M$ select the
	corresponding row of Table~\ref{tab:hidden}, choosing the active encoder with equal
	probabilities at a one-encoder point. Set $W=(J,M,C_1,C_2)$.
	Conditional on $J=j$, apply the construction of
	Section \ref{sec:hidden} with the test-channel parameters of
	the $j$th operating point. In particular, the
	crossover probabilities may depend on $(J,M)$,
	while the decoder in \eqref{eq:maskeddecoder} remains unchanged.
	For each component,
	the average reliability is still $\rho$.

	If the decoder also observed $J$, the calculation in Section~\ref{sec:hidden} would
	give the sum rate of each point separately. At a BSC point this follows directly
	from the fixed-row identity. At a one-encoder point, the posterior of $S_t=s$ given
	$(\hat X,\hat Y)=(h,h)$ is $\pi_s(1+suh)$ for either active encoder. Thus revealing
	the identity of that encoder would convey no additional information about $S_t$.
	The resulting average would be $\theta y_1+(1-\theta)y_2$.

	The local terms already condition on $J$ through $W$. For the remote term, independence
	of $S_t$ and $J$ gives
	\[
		I(S_t;\hat X,\hat Y\mid J)-I(S_t;\hat X,\hat Y)
		=I(S_t;J\mid\hat X,\hat Y).
	\]
	Consequently, \eqref{eq:maskedinfo} gives
	\begin{equation}\label{eq:mixloss}
		\mathcal I_t=\theta y_1+(1-\theta)y_2-I(S_t;J\mid\hat X,\hat Y).
	\end{equation}

	To prove that the last term in \eqref{eq:mixloss} is positive, consider the output
	$(+1,+1)$, which occurs with positive probability under both choices of $J$.
	Given this output and $J$, the posterior odds of $S_t=\sqrt t$ versus $S_t=-\sqrt t$
	are
	\[
		\left(\frac{1+\sqrt t\,z}{1-\sqrt t\,z}\right)^2
		\quad\text{and}\quad
		\frac{1+\sqrt t\,u}{1-\sqrt t\,u}
	\]
	for a BSC and a one-encoder point, respectively. On a single curve the odds are strictly
	increasing in its parameter and hence differ at distinct points. For contacts on different
	curves, equality of the odds would give $u=2z/(1+tz^2)$ by cross multiplication.
	However, \eqref{eq:contacts} and the identity $\tanh(2\at z)=2z/(1+z^2)$ imply
	\[
		\at u=c_0\lambda=(1+k)\{\at z-kz\at(kz^2)\}<2\at z,
		\qquad u<\frac{2z}{1+z^2}\le\frac{2z}{1+tz^2}.
	\]
	The two posterior distributions thus differ at an output of positive probability under
	both choices of $J$. It follows that $I(S_t;J\mid\hat X,\hat Y)>0$ for every $t$.
	The argument in Section~\ref{sec:hidden} applied to \eqref{eq:mixloss} gives
	\eqref{eq:strict}.

	If neither condition in \eqref{eq:matchset} holds, any minimizing mixture in
	\eqref{eq:uppermixture} either consists of a single interior point or uses two distinct
	points with positive weights. In the first case the perturbation on the corresponding
	curve proves strict inequality. In the second case the decrease is given by
	\eqref{eq:mixloss}. This proves necessity and completes the proof of
	\eqref{eq:matchset}. It remains to determine the ranges of the two conditions.

	\subsubsection{Range of the BSC condition}
	\emph{Small distortion.}
	Fix $0<k<1$ and take $t=1$. With $K=\at(kz^2)$, \eqref{eq:Btestcoeff} gives
	$c_1=a\at z-k(1+k)zK$. As $D\downarrow0$, we have $z\uparrow1$ and $K\le\at k$.
	Thus $c_1=a\at z+O(1)$ tends to $+\infty$. In particular, $c_1>0$ for sufficiently
	small $D$. Since $F_1=ag$, we have $F_1^*(c)=a\ln\cosh(c/a)$ for $c\ge0$.
	Using $\ln\cosh x=x+O(1)$ as $x\to+\infty$ gives
	\begin{align*}
		H_1-F_1^*(c_1)&=-a\ln(1-z^2)-(1+kz^2)K-a\ln\cosh(c_1/a)\\
		&=-a\ln(1-z^2)-a\at z+O(1)=\frac a2\ln\frac1{1-z}+O(1).
	\end{align*}

	Both tests in \eqref{eq:Btest} are therefore strict for sufficiently small positive $D$.

	\emph{Distortions near $1/2$.}
	For $k>1/3$, we show that no $t\in[k,1]$ satisfies \eqref{eq:Btest} for sufficiently
	small positive $z$. In the series \eqref{limits:eq:Fnu}, the factors
	$1-kt^{n-1}$ are bounded by one, so $F_t(x)=ax^2/2+O(x^4)$ and
	$F_t'(x)=ax+O(x^3)$ uniformly for $k\le t\le1$. By \eqref{eq:Btestcoeff},
	$c_t=az+O(z^3)>0$ for small $z>0$. The root $x_t$ of $F_t'(x_t)=c_t$
	satisfies $x_t\le c_t/a$ because $F_t''\ge a$. Substitution gives
	$x_t=c_t/a+O(c_t^3)$ and $F_t^*(c_t)=c_t^2/(2a)+O(c_t^4)$.
	Using $\at(kz^2)=kz^2+O(z^6)$, we obtain the uniform expansions
	\begin{equation}\label{eq:Bsmallz}
		c_t=az+O(z^3),\quad H_t=(1-2k)z^2+O(z^4),\quad
		H_t-F_t^*(c_t)=\frac{1-3k}{2}z^2+O(z^4).
	\end{equation}
	For $k>1/3$ the last difference is negative for every $t$ when $z>0$ is sufficiently small. Hence
	$B_2(p)<1/2$ for $p<1/3$.

	\emph{All distortions for $k\le1/3$.}
	The leading coefficient in the last expansion in \eqref{eq:Bsmallz} vanishes at
	$k=1/3$. We show directly that the single choice $t=k$ satisfies \eqref{eq:Btest}
	for every $z\in(0,1)$ when $0<k\le1/3$.

	We first bound the coefficients in \eqref{eq:Bcoeff} at $t=k$.
	The difference $k\at z-\sqrt k\at(\sqrt k\,z)$ vanishes at zero and has derivative
	$k(1-k)z^2/[(1-z^2)(1-kz^2)]$. Integrating and using
	$K\le kz^2/(1-k^2z^4)$ gives
	\begin{align*}
		B&=k(1-k)\int_0^z\frac{x^2\,dx}{(1-x^2)(1-kx^2)}-k^2zK\\
		&\ge kz^3\left(\frac{1-k}{3}-\frac{k^2}{1-k^2}\right)
		\ge \frac7{72}kz^3>0.
	\end{align*}
	Here $(1-k)/3-k^2/(1-k^2)$ decreases to $7/72$ at $k=1/3$.
	Termwise comparison of the power series gives $\at(x^2)\le x\at x$ for $0\le x<1$.
	With $x=\sqrt k\,z$, this yields
	\begin{equation}\label{eq:A3B}
		(A-3B)z=(1-3k)\lambda z/2+2\sqrt k\,z\at(\sqrt k\,z)
		\ge2K.
	\end{equation}
	In particular $A>B>0$ since $A-B=a\lambda/2$, and \eqref{eq:A3B} gives
	$Az\ge2K+3Bz>K$. Thus $c_k=A+B>0$.

	To bound $F_k^*(A+B)$ without solving the maximization,
	use the tangent to the convex function $x\mapsto F_k(\sqrt x)$
	at $z^2$. Writing $q=F_k'(z)=A+\tau z$ gives
	\[
		F_k(w)\ge F_k(z)+\frac q{2z}(w^2-z^2),\qquad
		F_k(z)\le zq/2,
	\]
	where the second inequality follows by setting $w=0$.
	Maximizing the resulting quadratic upper bound on $(A+B)w-F_k(w)$
	over the real line gives
	\[
		F_k^*(A+B)\le-F_k(z)+\frac{zq}{2}+\frac{(A+B)^2z}{2q}.
	\]
	To compare this bound with $H_k$, use
	$H_k=2zq-2F_k(z)-(1+kz^2)K$ and $F_k(z)\le zq/2$. Then
	\begin{align*}
		\frac{2q}{z}\{H_k-F_k^*(A+B)\}
		&\ge 2q^2-\frac{2qK}{z}(1+kz^2)-(A+B)^2\\
		&= A^2-2AB-B^2-\frac{2KA}{z}+2\tau(Az-K)\\
		&\ge B(A-B)+2\tau(Az-K)>0.
	\end{align*}
	In the equality we used $q=A+\tau z$ and $\tau=kK$.
	The last line follows by inserting $2K/z\le A-3B$ from \eqref{eq:A3B} and using
	$A>B>0$ and $Az>K$. Combining this result with \eqref{eq:Bsmallz} shows that
	$B_2(p)=1/2$ exactly when $p\ge p_2=1/3$.

	\emph{Limit of $B_2$.}
	To determine the left limit at $p_2$, recall that at $k=1/3$ both inequalities
	in \eqref{eq:Btest} are strict for $t=k$ and every $0<z<1$.
	For $k$ in a closed neighborhood of $1/3$ contained in $(0,1)$, the small-distortion
	estimate at $t=1$ is uniform since $\at k$ is bounded and $a$ stays bounded away from zero.
	It therefore covers $1-\delta<z<1$ for some common $\delta>0$.
	For any $0<\eta<1-\delta$, the strict inequalities at $t=k$ persist on
	$[\eta,1-\delta]$ for nearby $k$ by compactness and continuity, including continuity of
	$F_k^*$ as a maximum over $[0,1]$. The two choices of $t$ together cover $[\eta,1)$.
	Thus $B_2(p)\ge(1-\eta)/2$ for $p$ close enough to $p_2$.
	Letting $\eta\downarrow0$ proves $\lim_{p\uparrow p_2}B_2(p)=1/2$.

	\subsubsection{Range of the one-encoder condition}
	\emph{Distortions near $1/2$.}
	To find the limit of $k_E(u)$ as $u\downarrow0$, fix $k\in(0,1)$.
	At $u=0$, the continuous extension of \eqref{eq:PE} has a unique minimizer at
	$v=0$, since $g(v)>0$ for $v>0$ and $k\ell(v^2)\ge\ell(kv^2)$ by convexity.
	Compactness and uniqueness imply $v_e(k,u)\to0$. The second derivative in $v$ at
	$(u,v)=(0,0)$ is $2a>0$. Extending $u,v$ to a neighborhood of zero, the analytic implicit
	function theorem applied to \eqref{eq:Ederivv} gives a unique stationary branch there.
	The linear terms in that equation yield
	\[
		v_e=\frac{k+2}{2(1+k)}u+O(u^3).
	\]
	The branch is odd by uniqueness and invariance of $\mathcal P$ under simultaneous
	sign reversal of $u,v$. Substituting into \eqref{eq:PE} and using
	$k\ell(v^2)-\ell(kv^2)=O(v^4)$ gives
	\begin{equation}\label{eq:Esmallu}
		\begin{aligned}
			\Delta_E(k,u)&=\left\{\frac{1-k}{2}+\frac k4
			-(1-k)\left(\frac{k+2}{2(1+k)}\right)^2\right\}u^2+O(u^4)\\
			&=\frac{3k^2+3k-2}{4(1+k)^2}u^2+O(u^4).
		\end{aligned}
	\end{equation}
	Let $k_s=(\sqrt{33}-3)/6$. For any fixed $0<k_-<k_s<k_+<1$, the quadratic coefficient
	is negative at $k_-$ and positive at $k_+$. Thus $k_-<k_E(u)<k_+$ for all sufficiently
	small $u>0$ by strict increase of $\Delta_E(k,u)/a$ in $k$.
	Letting $k_\pm$ approach $k_s$ yields $\lim_{u\downarrow0}k_E(u)=k_s$.

	\emph{Strict inequality at the limiting threshold.}
	We next show that $\Delta_E(k_s,u)<0$ for all $0<u<1$. The strict increase of
	$\Delta_E(k,u)/(1-k)$ in $k$ then excludes the one-encoder condition for every
	$k\le k_s$. Take $k=k_s$ and evaluate \eqref{eq:PE} at $v=qu$, where
	$q=(k_s+2)/(2(1+k_s))=(1+\sqrt{33})/8$. This choice makes the quadratic coefficient
	in \eqref{eq:Esmallu} vanish. Using
	$\ell(x)=-x+\sum_{n\ge2}x^n/[n(n-1)]$ together with \eqref{eq:g} and the series
	for $\ln(1-u^2)$ and $\at u$, we find that the coefficient of $u^{2n}$ in
	$\mathcal P(k,u,qu)$ for $n\ge2$ is
	\begin{equation}\label{eq:Cn}
		d_n=\frac{2-k}{4n}-\frac{kq^2}{4(n-1)}
		+\frac{(1-k)q^{2n}}{n(2n-1)}
		-\frac{2(1-k)q^2}{2n-1}
		+\frac{(k-k^n)q^{2n}}{2n(n-1)} .
	\end{equation}
	Here \eqref{eq:Cn} gives $d_2=-37/512+\sqrt{33}/1536<0$. For $n\ge3$,
	use $q^{2n}\le q^6$, $4/(2n-1)\le4/5$ and $2/(n-1)\le1$
	in the positive terms, and $n/(n-1)\ge1$, $8n/(2n-1)\ge4$
	in the negative terms. Then
	\begin{align*}
		4nd_n&\le (2-k)-\{k+4(1-k)\}q^2+\{4(1-k)/5+k\}q^6\\
		&=\frac{10849}{40960}-\frac{5773\sqrt{33}}{122880}<0 .
	\end{align*}
	The series converges for $0<u<1$, so
	$\Delta_E(k_s,u)\le \mathcal P(k_s,u,qu)<0$. Hence $k_E(u)>k_s$
	throughout the open interval.

	\emph{Limit as $u$ approaches one.}
	For fixed $0<k<1$, take $v=u$ in \eqref{eq:PE}. Substituting
	$u\at u=g(u)-\tfrac12\ln(1-u^2)$ gives $a/[2(1+k)]-k(1-u^2)/4$ as the
	coefficient of $\ln(1-u^2)$.
	Since $g,\ell$ are bounded and $(1-u^2)\ln(1-u^2)\to0$, we obtain
	\[
		\Delta_E(k,u)\le\mathcal P(k,u,u)
		=\frac{a}{2(1+k)}\ln(1-u^2)+O(1)\longrightarrow-\infty
		\qquad (u\uparrow1).
	\]
	Consequently $k_E(u)>k$ for all $u$ sufficiently close to one.
	As this holds for every $k<1$, we have $k_E(u)\to1$, completing \eqref{eq:kE}.

	\emph{The boundary in the $(p,D)$ plane.}
	For $P(x)=\mathcal P(k,u,\sqrt x)$, the stationarity condition gives
	$\partial_v^2\mathcal P(k,u,v_e)=4v_e^2P''(v_e^2)>0$. By the analytic implicit
	function theorem, $v_e(k,u)$ is analytic on $(0,1)^2$. Moreover,
	\[
		\partial_k\frac{\Delta_E(k,u)}{1-k}
		=\left.\partial_k\frac{\mathcal P(k,u,v)}{1-k}\right|_{v=v_e}>0.
	\]
	The equality uses stationarity. Strict positivity follows from the derivative of
	$k(1-v^2)/(4a)$ in the coefficient of $-\ln(1-u^2)$, together with the monotonicity
	of the other terms established in \eqref{eq:Esecant} and the preceding argument.
	A second application of the analytic implicit function theorem shows that $k_E$ is
	analytic on $(0,1)$. Substituting $p=(1-k)/2$ and $D=(1-c_0u)/2$ at $k=k_E(u)$
	gives \eqref{eq:Eboundary} and $p_1=(1-k_s)/2$.

	For $k>k_s$, \eqref{eq:Esmallu} is positive for all sufficiently small $u>0$.
	For $k\le k_s$ the one-encoder condition fails for every $0<u<1$.
	Hence $B_1(p)<1/2$ exactly when $p<p_1$. Finally, for each fixed $u\in(0,1)$,
	strict negativity at $k_s$ persists for nearby $k$ by continuity.
	The condition therefore fails at $D=(1-c_0u)/2$, so no smaller $d$ can belong to
	the defining set for $B_1$ in \eqref{eq:B12}. Thus
	\[
		\liminf_{p\uparrow p_1} B_1(p)\ge \frac{2-(1+k_s)u}{4}.
	\]
	Letting $u\downarrow0$ and using $B_1(p)\le1/2$ proves
	$\lim_{p\uparrow p_1}B_1(p)=1/2$ and completes the proof. \hfill$\square$

	\subsection{Numerical Evaluation}\label{sec:numerics}
	
	Fig.~\ref{fig:regions}(a) illustrates the regions where the two bounds
	coincide, as determined numerically from \eqref{eq:matchset}. We obtain
	the curves $B_1(p)$ and $B_2(p)$ by tracing the boundaries
	of the equality intervals adjacent to $D=1/2$ and $D=0$,
	respectively. The definitions in \eqref{eq:B12} allow for additional
	intervals of equality away from these endpoints.
	The numerical results provide no evidence of such intervals
	but do not exclude their existence.

	For the computations in Fig.~\ref{fig:regions}(b) and Fig.~\ref{fig:RD}, the spacing in
	both $p$ and $D$ is $1/800$.
	The upper bound is given by the lower convex envelope
	in \eqref{eq:uppermixture}, or equivalently by the supporting-line
	representation in \eqref{eq:upperdual}. In particular, any feasible
	convex combination in \eqref{eq:uppermixture} provides an upper estimate
	of $\overline R(D)$.
	To evaluate the lower bound at a fixed $t$, we solve
	\eqref{eq:scalarroots} on $[0,1)$, taking the largest root of the second equation
	when $A=0$, and maximize the resulting concave objective over $\mathcal C_t$.
	The search over $t\in[k,1]$ uses several starting points followed by local refinement.
	Let $\widehat R_{\mathrm{ub}}(D)$ denote the value of
	a feasible convex combination in \eqref{eq:uppermixture}, and let
	$\widehat R_{\mathrm{lb}}(D)$ denote the value of
	the objective in \eqref{eq:lower} at a feasible parameter vector,
	with the two inner maxima evaluated exactly.
	Then
	\[
	\begin{aligned}
		\widehat R_{\mathrm{ub}}(D)
		&\ge \overline R(D),\\
		\widehat R_{\mathrm{lb}}(D)
		&\le \underline R(D).
	\end{aligned}
	\]
	Consequently,
	\[
	\widehat R_{\mathrm{ub}}(D)
	-\widehat R_{\mathrm{lb}}(D)
	\ge
	\overline R(D)-\underline R(D).
	\]
	Thus, numerical optimization errors can lead to
	an overestimate of the difference between the bounds.
	To control the numerical errors in the two inner
	maximizations, suppose that the maximizing solutions
	of \eqref{eq:scalarroots} are bracketed by $[l_u,r_u]$ and $[l_v,r_v]$,
	respectively. Since $F_t$ is nondecreasing on $[0,1]$
	and $A+B,A,\tau\ge 0$, we have
	\[
	\begin{aligned}
		F_t^*(A+B)
		&\le (A+B)r_u-F_t(l_u),\\
		L_t(A,\tau)
		&\le 2Ar_v+\tau r_v^2-2F_t(l_v).
	\end{aligned}
	\]
	Using these upper estimates in the subtracted term
	of \eqref{eq:lower} preserves the direction of the lower bound.
	We use the exact expressions from Theorem~\ref{thm:matching} wherever its equality
	conditions hold and the values in \eqref{eq:boundaryvalues} on the grid edges.

	The examples in Fig.~\ref{fig:RD} illustrate the distinction between the two thresholds.
	For $p=0.2$, the two constructions are optimal near opposite endpoints. For $p=0.3$,
	the bounds differ for $D$ sufficiently close to $1/2$ from below, although both tend
	to zero. For $p=0.4$, the two-BSC construction attains the minimum sum rate for all $D$.

	\section{Conclusion}\label{sec:conclusion}

In this paper, we have characterized the minimum sum rate for
two-terminal source coding of a DSBS under equal Hamming distortion
constraints over a substantial portion of the source--distortion
parameter space. Going beyond the general low-distortion
characterization in~\cite{CSX}, we have explicitly identified
optimal test channels and established analytical conditions under
which their optimality extends beyond the high-resolution regime.

Our results reveal how the interplay between source correlation
and reconstruction fidelity influences the choice of an optimal
coding scheme. At sufficiently small distortions, two BSCs with
independent noises are optimal for every $0<p<1/2$. Remarkably,
when $p\ge1/3$, their optimality extends over the entire distortion
range. In contrast, when $p<(9-\sqrt{33})/12$ and the distortion
is sufficiently close to $1/2$, it is optimal for the encoders
to take turns describing their respective source components,
with each description serving both reconstruction purposes.

A key feature of our analysis is the correspondence between the
two BT coding constructions and the two extremal configurations
arising in the converse. This correspondence enables us to
establish necessary and sufficient conditions for the proposed
upper and lower bounds to coincide. Our analysis also reveals
a fundamental difference in the role of time-sharing in the
two bounds. In particular, the additional flexibility afforded
by the auxiliary random variables in the WA outer bound can
lead to a strict gap between the bounds derived in this paper.

The main remaining challenge is to characterize the minimum
sum rate in the region where our bounds differ. In particular,
it remains to determine whether more general BT test channels
can improve upon the achievable bound in~\eqref{eq:uppermixture}
and whether the BT inner bound itself is optimal throughout
the source--distortion parameter space. Resolving these questions,
even for this seemingly simple binary source model, may provide
further insight into the capabilities and limitations of BT
coding for multiterminal source coding in general.

	\FloatBarrier
	\appendices

	\section{Proof of Lemma~\ref{limits:lem:domination}}\label{app:domination}
	We first dispose of two boundary cases. If $\beta=0$, then $h=w=0$, and
	convexity of $f$ gives $2\delta F(r/2)\le(\delta/2)F(r)=\alpha F(r)$.
	If $r=0$, then $w=0$ and convexity of $F$ gives
	$2\delta F(h/2)\le\delta F(h)\le(1-\beta)F(h)$.
	In what follows, $\beta,r>0$. Since $2\alpha\beta\le\theta$, we have $0\le w\le r$.

	\emph{Case $\beta\ge1/2$.}
	Since $\delta\le\min\{\alpha,1-\beta\}$, convexity gives
	$\delta F(r)+\delta F(h)\ge2\delta F(v)$. The remaining weights in the first
	distribution satisfy
	\[
		(\alpha-\delta)+(1-\alpha)=\theta,\qquad
		(\alpha-\delta)r+(1-\alpha)\frac{\alpha r}{1-\alpha}=2\alpha\beta r=\theta w.
	\]
	Applying Jensen's inequality to these two terms gives the lower bound $\theta F(w)$.

	\emph{Case $0<\beta<1/2$.}
	In this case $\delta$ can exceed $\alpha$. We reduce the assertion to a family of
	piecewise linear inequalities in the squared arguments of $f$.
	Set $\mu=\alpha/(1-\alpha)\in[0,1]$, $\nu=(1-\beta)/\beta>1$, and $x=h/r$.
	With $w=r\omega$, we have
	\begin{equation*}
		L=(1+\mu)(1+\nu)\theta=1+\mu+(1-\mu)\nu\ge2,\qquad
		\omega=\frac{2\mu}{L}\le\mu.
	\end{equation*}
	For later use, put
	\[
		C=(1+\nu)\mu^2-L\omega^2=\mu^2(1+\nu-4/L)\ge0.
	\]
	Interpolate $f$ linearly at zero, one, and the squared arguments in
	\eqref{limits:eq:domination}. The interpolant is a nonnegative linear combination
	of $(s-c)_+=\max\{s-c,0\}$ for $c\ge0$. Indeed, the coefficient at $c=0$ is the
	initial slope and each subsequent coefficient is an increase in slope. The interpolant
	agrees with $f$ at every argument needed here. Taking $c=r^2y^2$ and multiplying the
	difference in \eqref{limits:eq:domination} by $(1+\mu)(1+\nu)/r^2$, it suffices to show for every $y\ge0$ that
	\begin{align*}
		S(y)={}&\mu(1+\nu)(1-y^2)_++(1+\nu)(\mu^2-y^2)_+
		+(1+\mu)\nu(x^2-y^2)_+\\
		&+(1+\mu)(\nu^2 x^2-y^2)_+
		-L(\omega^2-y^2)_+-\mu\nu\bigl((1+x)^2-4y^2\bigr)_+\ge0.
	\end{align*}
	As a function of $y^2$, the sum of the first four terms is affine
	between consecutive points of the ordered set $\{0,\mu^2,1,x^2,\nu^2 x^2\}$.
	The last two terms are concave there. Thus $S$ takes its minimum on each such interval
	at an endpoint. Since $\omega,(1+x)/2\le\max\{1,\nu x\}$, all terms vanish beyond
	the last endpoint. We check the five values in turn.

	\emph{At $y=0$.} Collecting terms gives
	\begin{equation*}
		S(0)=C+\mu(1-\nu x)^2+\nu(1+\nu)x^2\ge0.
	\end{equation*}

	\emph{At $y=1$.} Both negative terms vanish if $x\le1$. If $x>1$, then
	\[
		S(1)\ge(1+\mu)\nu(x^2-1)-\mu\nu((1+x)^2-4)
		=\nu(x-1)(x+1-2\mu)\ge0.
	\]

	\emph{At $y=\mu$.} Since $\omega\le\mu$, the term
	$-L(\omega^2-\mu^2)_+$ vanishes.
	If $1+x\le 2\mu$, the other subtracted term also
	vanishes, and hence $S(\mu)\ge 0$.
	It remains to consider $1+x>2\mu$, in which case
	$S(\mu)=J_\mu(x)$, where
	\begin{align*}
		J_\mu(x)={}&\mu(1+\nu)(1-\mu^2)-\mu\nu((1+x)^2-4\mu^2)\\
		&+(1+\mu)\{\nu(x^2-\mu^2)_++(\nu^2x^2-\mu^2)_+\}.
	\end{align*}
	We bound $J_\mu(x)$ from below by minimizing it over
	all $x\ge 0$. For $\mu=0$, the desired inequality
	is immediate. For $\mu>0$, $J_\mu(x)$ is nonincreasing
	on $[0,\mu/\nu]$. Its right derivative at $\mu/\nu$ is $2\mu^2(\nu-1)\ge0$.
	Beyond this point the derivative increases with slope at least
	$2\nu[(1+\mu)\nu-\mu]>0$ and jumps upwards at $x=\mu$. Hence
	\begin{equation*}
		S(\mu)=J_\mu(x)\ge J_\mu(\mu/\nu)
		=\mu(1-\mu)^2+\frac{\mu^3(\nu-1)(3\nu+1)}{\nu}\ge0.
	\end{equation*}
	This completes the proof of $S(\mu)\ge 0$ in both cases.

	\emph{At $y=x$.} If $x\ge1$, both negative terms vanish. For $x<1$, the last
	term is active since $1+x>2x$. If $x\ge\omega$, discarding
	$(1+\nu)(\mu^2-x^2)_+$ gives
	\begin{equation*}
		S(x)\ge\mu(1-\nu x)^2+(\nu-1)(2\mu+\nu+1)x^2\ge0.
	\end{equation*}
	If $x<\omega\le\mu$, restoring this term and subtracting $L(\omega^2-x^2)$ gives
	\begin{equation*}
		S(x)=C+\mu(1-\nu x)^2+(\nu-1)(\mu+\nu+1)x^2\ge0.
	\end{equation*}

	\emph{At $y=\nu x$.} If $\nu x\ge1$, both negative terms vanish.
	Suppose $\nu x<1$. If $1+x\le2\nu x$, only the term with $\omega$ needs to be
	controlled. The first two terms suffice since $1\ge\mu\ge\omega$ and their weights
	sum to $(1+\mu)(1+\nu)=L+2\mu\nu$. If $1+x>2\nu x$ and $\nu x\ge\omega$,
	discarding $(1+\nu)(\mu^2-\nu^2x^2)_+$ gives
	\begin{equation*}
		S(\nu x)\ge\mu(1-\nu x)^2+\frac{\mu(\nu-1)(3\nu+1)}{\nu}(\nu x)^2\ge0.
	\end{equation*}
	Finally, if $1+x>2\nu x$ and $\nu x<\omega$, expansion gives
	\begin{equation*}
		S(\nu x)=C+\mu(1-\nu x)^2
		+\frac{\mu(\nu-1)(2\nu+1)}{\nu}(\nu x)^2\ge0.
	\end{equation*}
	This proves \eqref{limits:eq:domination} for every term of the interpolant and hence for $f$. \hfill$\square$

	\section{Proof of Lemma~\ref{lem:chord}}\label{app:chord}
	We first show that $v_e>v_0$. We then bound the number of sign changes of
	$\psi''$ and use an endpoint estimate to prove that $\psi(x)/x$ is nondecreasing.

	At $v=v_0$, we have $(1-v_0^2)^2=1-u^2$. The logarithm in \eqref{eq:Ederivv}
	is therefore $-2\ln(1-kv_0^2)>0$. To compare the first two terms,
	use $u=v_0\sqrt{2-v_0^2}$. Integrating the derivative bound
	\[
		\frac{d}{dv}\at(v\sqrt{2-v^2})
		=\frac{2}{(1-v^2)\sqrt{2-v^2}}\ge\frac{\sqrt2}{1-v^2}
	\]
	from zero to $v_0$ gives $\at u\ge\sqrt2\at v_0$.
	Since $(k+2)/(2(1+k))\ge3/4>1/\sqrt2$, \eqref{eq:Ederivv} is negative
	at $v_0$. Strict convexity in $v^2$ implies $v_e>v_0$.

	\emph{Sign changes of the second derivative.}
	Since $(\psi(x)/x)'=[x\psi'(x)-\psi(x)]/x^2$, set
	$N(x)=x\psi'(x)-\psi(x)$. Then $N(0)=0$ and $N'(x)=x\psi''(x)$.
	We show that $\psi''$ can change sign at most once, from positive to negative.

	For $n\ge2$, the coefficient of $x^n$ from the logarithmic term in \eqref{eq:GammaE}
	is $-u^{2n}/(4n)-v^2u^{2n-2}/[4(n-1)]$. The terms $-2g(\sqrt x\,v)$
	and $\ell(xv^2)/2$ together contribute $v^{2n}/[2n(n-1)(2n-1)]$.
	Adding $vu^{2n-1}/(2n-1)$ from the $\at$ term gives the coefficient
	\begin{equation}\label{eq:Bn}
		\frac{u^{2n}b_n(r)}{4n(n-1)(2n-1)},\quad
		b_n(r)=2r^{2n}-1+2n(1-r)-n(2n-1)(1-r)^2,\quad r=v/u.
	\end{equation}
	All series may be differentiated termwise on $[0,1]$ because $u,v<1$.
	For $r\ge1$, we have $b_n(1)=1$, $b_n'(1)=2n$, and
	$b_n''(r)=2n(2n-1)(2r^{2n-2}-1)>0$.
	Thus $\psi$ is convex, and \eqref{eq:chord} follows from $\psi(0)=0$.

	For $r<1$, put $e=1-r$. We show that $b_n(r)$ decreases strictly with $n$.
	If $(4n+1)e<2$, Bernoulli's inequality yields
	$2(1+r)r^{2n}\ge2(2-e)(1-2ne)=2\{2-(4n+1)e\}+4ne^2$. For $(4n+1)e\ge2$, the quantity $2-(4n+1)e$ is
	already nonpositive. Subtracting consecutive coefficients in \eqref{eq:Bn} therefore gives
	\[
		b_{n+1}(r)-b_n(r)
		=e\{2-(4n+1)e-2(1+r)r^{2n}\}<0.
	\]
	It follows that the coefficients of $\psi''$ can change sign at most once, from positive
	to negative. This also holds for $\psi''$ on $(0,1)$. Indeed, if both signs occur,
	divide its series by the highest power with a positive coefficient.
	The positive terms then have nonpositive exponents and the negative terms have positive
	exponents. The resulting function is nonincreasing and has the same sign as $\psi''$.

	\emph{Endpoint estimate.}
	It remains to show that $N(1)>0$ for $v_0\le v<u$.
	Differentiating \eqref{eq:GammaE} and using \eqref{eq:gidentities} gives
	\begin{equation}\label{eq:eta}
		4\{\psi'(1)-\psi(1)\}
		=4g(v)-v^2-2v\at u-\ln(1-u^2)
		-\frac{(u-v)^2}{1-u^2}.
	\end{equation}
	With $u$ fixed, the derivative of the right side with respect to $v$ is
	\[
		2(\at v-v)+2\left(\frac{u-v}{1-u^2}-(\at u-\at v)\right)\ge0
	\]
	for $v\le u$, by integrating $1/(1-x^2)$ from $v$ to $u$.
	It suffices to evaluate \eqref{eq:eta} at $v=v_0$. Along this boundary let
	$s=\sqrt{2-v^2}$, so $u=vs$, $1-u^2=(1-v^2)^2$, and
	$(u-v)/(1-v^2)=v/(s+1)$.
	The right side of \eqref{eq:eta} becomes
	\[
		v\left[4\at v-2\at(vs)
		-v\{1+(s+1)^{-2}\}\right].
	\]
	The bracket vanishes at zero. Differentiating along the boundary with $s'=-v/s$ gives
	\[
		\frac{4}{1-v^2}\left(1-\frac1s\right)
		-1-\frac{1}{(s+1)^2}-\frac{2v^2}{s(s+1)^3}
		=\frac{v^2(s+3)}{(s+1)^3}>0,
	\]
	where we used $1-v^2=s^2-1$. Thus $N(1)>0$.
	Since $N'$ changes sign at most once and only from positive to negative,
	$N(x)\ge\min\{N(0),N(1)\}=0$ on $[0,1]$.
	Consequently $\psi(x)/x\le\psi(1)$ for $0<x\le1$, and $\psi(0)=0$
	completes the proof of \eqref{eq:chord}. \hfill$\square$
	
	\section*{Acknowledgment}
	This work was supported in part by a grant providing access to
OpenAI models through the ChatGPT for Academic Researchers program.
The authors used GPT-6 Astra to assist in revising the statement
and proof of Theorem~\ref{thm:matching}, which establishes
necessary and sufficient conditions for the two sum-rate bounds
to coincide. The model was also used to check selected perturbation
formulas numerically and to assist with manuscript editing.
The authors assume full responsibility for the problem formulation,
the overall proof strategy, and the correctness of all results
presented in this paper.


\begin{thebibliography}{99}
		\bibitem{Shannon} C. E. Shannon, ``Coding theorems for a discrete source with a fidelity criterion,'' in \emph{IRE Nat. Conv. Rec.}, vol. 7, pt. 4, pp. 142--163, Mar. 1959.
		\bibitem{SW} D. Slepian and J. K. Wolf, ``Noiseless coding of correlated information sources,'' \emph{IEEE Trans. Inf. Theory}, vol. 19, no. 4, pp. 471--480, Jul. 1973.
		\bibitem{WZ} A. D. Wyner and J. Ziv, ``The rate-distortion function for source coding with side information at the decoder,'' \emph{IEEE Trans. Inf. Theory}, vol. 22, no. 1, pp. 1--10, Jan. 1976.
		\bibitem{BY} T. Berger and R. W. Yeung, ``Multiterminal source encoding with one distortion criterion,'' \emph{IEEE Trans. Inf. Theory}, vol. 35, no. 2, pp. 228--236, Mar. 1989.
		\bibitem{Berger} T. Berger, ``Multiterminal source coding,'' in \emph{The Information Theory Approach to Communications}, G. Longo, Ed., CISM Courses and Lectures, vol. 229. Vienna, Austria: Springer, 1978, pp. 171--231.
		\bibitem{Tung} S.-Y. Tung, ``Multiterminal source coding,'' Ph.D. dissertation, School of Electrical Engineering, Cornell Univ., Ithaca, NY, USA, 1978.
		\bibitem{KM} J. K\"orner and K. Marton, ``How to encode the modulo-two sum of binary sources,'' \emph{IEEE Trans. Inf. Theory}, vol. 25, no. 2, pp. 219--221, Mar. 1979.
		\bibitem{WKA} A. B. Wagner, B. G. Kelly, and Y. Altu\u{g}, ``Distributed rate-distortion with common components,'' \emph{IEEE Trans. Inf. Theory}, vol. 57, no. 7, pp. 4035--4057, Jul. 2011, doi: 10.1109/TIT.2011.2145570.
		\bibitem{ZB} R. Zamir and T. Berger, ``Multiterminal source coding with high resolution,'' \emph{IEEE Trans. Inf. Theory}, vol. 45, no. 1, pp. 106--117, Jan. 1999.
		\bibitem{WTV} A. B. Wagner, S. Tavildar, and P. Viswanath, ``Rate region of the quadratic Gaussian two-encoder source-coding problem,'' \emph{IEEE Trans. Inf. Theory}, vol. 54, no. 5, pp. 1938--1961, May 2008, doi: 10.1109/TIT.2008.920343.
		\bibitem{CEO} T. Berger, Z. Zhang, and H. Viswanathan, ``The CEO problem,'' \emph{IEEE Trans. Inf. Theory}, vol. 42, no. 3, pp. 887--902, May 1996.
		\bibitem{Oohama} Y. Oohama, ``The rate-distortion function for the quadratic Gaussian CEO problem,'' \emph{IEEE Trans. Inf. Theory}, vol. 44, no. 3, pp. 1057--1070, May 1998.
        \bibitem{WCW}
J. Wang, J. Chen, and X. Wu,
``On the sum rate of Gaussian multiterminal source coding:
New proofs and results,''
\emph{IEEE Trans. Inf. Theory}, vol. 56, no. 8,
pp. 3946--3960, Aug. 2010.

\bibitem{WC13}
J. Wang and J. Chen,
``Vector Gaussian two-terminal source coding,''
\emph{IEEE Trans. Inf. Theory}, vol. 59, no. 6,
pp. 3693--3708, Jun. 2013.

\bibitem{WC14}
J. Wang and J. Chen,
``Vector Gaussian multiterminal source coding,''
\emph{IEEE Trans. Inf. Theory}, vol. 60, no. 9,
pp. 5533--5552, Sep. 2014.
		\bibitem{CW} T. A. Courtade and T. Weissman, ``Multiterminal source coding under logarithmic loss,'' \emph{IEEE Trans. Inf. Theory}, vol. 60, no. 1, pp. 740--761, Jan. 2014, doi: 10.1109/TIT.2013.2288257.
		\bibitem{WA} A. B. Wagner and V. Anantharam, ``An improved outer bound for multiterminal source coding,'' \emph{IEEE Trans. Inf. Theory}, vol. 54, no. 5, pp. 1919--1937, May 2008, doi: 10.1109/TIT.2008.920249.
		\bibitem{CSX} J. Chen, H. Sun, and Y. Xu, ``Rate region of two-terminal source coding at low distortions,'' \emph{arXiv:2612.09050}, Dec. 2026.
		\bibitem{ASJ} S. Avasarala, S. Sriram, and S. Jana, ``On Berger--Tung inner bound for sum-rate versus sum-distortion problem,'' in \emph{Proc. Int. Symp. Inf. Theory Appl. (ISITA)}, Kapolei, HI, USA, Oct. 2020, pp. 56--60, doi: 10.34385/proc.65.A01-12.
		\bibitem{Yu} L. Yu, ``Gray--Wyner and mutual information regions for doubly symmetric binary sources and Gaussian sources,'' \emph{IEEE Trans. Inf. Theory}, vol. 69, no. 10, pp. 6251--6268, Oct. 2023.
	\end{thebibliography}
\end{document}